\documentclass[trackchanges,twocolumn,amsmath]{aastex701}

\newcommand{\kmsMpc}{\ensuremath{\text{km s}^{-1}\text{ Mpc}^{-1}}\xspace}

\usepackage{url}
\usepackage{appendix}
\usepackage{xspace}
\usepackage{booktabs}

\let\listofchanges\undefined

\usepackage[deletedmarkup=xout,commentmarkup=uwave,commandnameprefix=ifneeded]{changes}
\usepackage{xcolor}

\definechangesauthor[name=Max, color=teal]{MI}
\definechangesauthor[name=Will, color=cyan]{WF}

\begin{document}

\title{Spectral Siren Cosmology with a Redshift Evolving Black Hole Mass Distribution}

\author[0000-0002-6437-5229]{Abigail Moran}
\email{abigail.moran@columbia.edu}
\affiliation{Department of Astronomy, Columbia University,  New York, NY 10027, USA}

\author[0000-0001-8830-8672]{Maximiliano Isi}
\affiliation{Department of Astronomy, Columbia University,  New York, NY 10027, USA}
\affiliation{Center for Computational Astrophysics, Flatiron Institute, 162 Fifth Ave, New York, NY 10010, USA}
\email{}

\author[0000-0003-1540-8562]{Will M. Farr}
\email{will.farr@stonybrook.edu}
\email{wfarr@flatironinstitute.org}
\affiliation{Department of Physics and Astronomy, Stony Brook University, Stony Brook NY 11974, USA}
\affiliation{Center for Computational Astrophysics, Flatiron Institute, 162 Fifth Ave, New York, NY 10010, USA}

\begin{abstract}
Spectral-siren cosmology with gravitational waves relies on features of the binary black hole mass spectrum to constrain the expansion history of the Universe. We investigate how theoretical uncertainty in the mass-spectrum shape affects the joint inference of cosmological and astrophysical parameters, with a particular focus on the impact of redshift evolution on measurements of the Hubble constant, $H_0$. To this end, we simulate gravitational wave observations of black-hole mergers using a parametric population model that allows the position and shape of mass-spectrum peaks to evolve over cosmic time in an astrophysically motivated way. We first analyze GWTC-5 data, and find that the choice of pairing function between primary and secondary black hole masses has an impact on the resulting cosmological inference. We then forecast cosmological constraints for simulated datasets representing observations in $2030$ and $2040$. Accounting for possible redshift evolution in the mass distribution, rather than assuming it to be stationary, introduces significant degeneracies between population-evolution and cosmological parameters, limiting the precision of $H_0$ inference. With O5-like ($2030$) data and fixed $w$ and $\Omega_m$, we forecast a fractional uncertainty on $H_0$ of $19.6\%$ when the peaks near $10\,M_\odot$ and $35\,M_\odot$ are both free to evolve with redshift. The uncertainty falls to $5.6\%$ if only the high-mass peak is free to evolve. In a population without the low-mass peak, a stationary high-mass peak yields a fractional uncertainty of $6.6\%$. These results demonstrate that spectral siren cosmology can accommodate redshift evolution in the binary-black-hole mass distribution, but that the precision of cosmological constraints depends critically on the presence of features that remain stationary with redshift.
\end{abstract}


\section{Introduction}\label{sec:intro}

The first four observing runs of the LIGO-Virgo-KAGRA (LVK) network \citep{aLIGO, AdVirgo, KAGRA} have revealed a population of merging binary-black-holes (BBHs) out to $z \sim 1.5$ \citep{GWTC6_intro}. This population traces a mass distribution with a robust peak near $10\, M_\odot$, an additional peak-like feature near $35\, M_\odot$ \citep{GWTC2_pop, LIGO_GWTC3_mergers, GWTC4_pop, GWTC5_rates, GWTC6_pop}. These features have been characterized, with a range of flexibility, using approaches such as Gaussian-processes, splines, and hybrid models combining peaks with an underlying power law \citep[e.g.,][]{Kovetz, TalbotThrane, Tiwari, Edelman22, Edelman23, Ray23, bump, GP_BHfit, GWTC5_rates}.

The BBH mass spectrum traces stellar evolution physics and binary merger histories; it therefore can, in principle, be used to disentangle the formation channels underlying the observed BBH population \citep[e.g.,][]{Zevin21, form_rev, MandelFarmer22, MandelBroekgaarden22, GerosaFishbach21}.
Understanding the origins of its features is essential for distinguishing between competing formation scenarios (e.g., isolated binary evolution versus dynamical formation in globular clusters), and for extracting robust information about stellar physics and cosmic star formation history \cite[e.g.,][]{Gaia_BBH, exp_evo_2peak, Ye24, Willcox26}.

Features in the BBH mass distribution are also potential sources of cosmological information. In particular, such features can be used to constrain cosmological parameters such as the Hubble constant, $H_0$ \citep{will_forecast, GWTC5_cosmo}.
Gravitational wave (GW) detectors measure the \textit{redshifted} mass of merging BBHs, therefore GW-derived mass measurements are inherently degenerate with the redshift of a given system. On the other hand, GW detectors do directly measure the luminosity distance of the system. To map between redshift and distance, then, one needs to disambiguate between mass and redshift.

The mass-redshift degeneracy can be broken by electromagnetic (EM) counterparts: when the host galaxy of a merging system is identified, it provides an independent redshift measurement, as demonstrated by the binary neutron star merger GW170817 \citep{GW170817,GW170817_H0}. However, such multimessenger detections are rare, particularly for BBH mergers \citep{AGN_BBH_EM, EM_gen, BBH_EM_candidate}, 
and may become increasingly difficult to obtain at the much greater distances probed by next-generation GW detectors \citep{XG_horizon}.

Alternatively, overdensities and dips in the source-frame mass spectrum provide characteristic mass scales that can be tracked across redshifts, offering a statistical handle on redshift without requiring an EM counterpart  \citep{Taylor12, will_forecast, Chernoff93}.
Crucially, such \emph{spectral-siren} measurements of $H_0$ are complementary to any EM-based measurement, and thus could help resolve the ``Hubble tension'' \citep{hubble_tension_review} between local SH0ES measurements \citep{SH0ES_2022} and early-universe cosmic-microwave-background measurements \citep{planck_18}. 

An extension of this approach marginalizes over the likely location of each GW source to statistically identify host redshifts from galaxy catalogs rather than from population features in the mass spectrum alone \citep{Schutz:1986gp}. Forecasts suggest that such \emph{dark-siren} techniques could reach percent-level precision on $H_0$ with hundreds to thousands of well-localized events \citep{Muttoni23, ZhuChen23}.
This approach is not mutually exclusive with the spectral-siren method explored here, and the two are often combined in practice \citep[e.g.,][]{GWTC5_cosmo, Gray23}.
A related approach uses spatial cross-correlations between GW sources and galaxies to constrain the distance--redshift relation \citep{Oguri:2016dgk, Mukherjee21, Mukherjee24, Pedrotti25, Pan26, corr_XG, Cheng:2026atn}.

Within the spectral-siren framework, a range of methods have been developed to jointly infer BBH mass distribution and cosmological parameters, differing primarily in how much structure they assume for the mass spectrum \textit{a priori}. Non-parametric approaches, such as the Gaussian-process fits of \citet{BGP_GWTC3} and \citet{Farah_popcosmo}, aim to remain agnostic to the detailed shape of the mass spectrum, letting the data determine its features with minimal functional assumptions.
This flexibility can increase the variance of the inferred parameters.
These approaches allow the \textit{total} merger rate to evolve with redshift, under varying prescriptions for this evolution.
Applied to the BBH-only sample from GWTC-4 \citep{GWTC4}, the astrophysics-informed Gaussian process of \citet{GP_MaganaPalmese} yields $H_0=61^{+29}_{-13}\,\kmsMpc$ \citep{cosmo_fit_TC4}. We state all measurement uncertainties at $68\%$ credibility, unless otherwise stated.

Parametric approaches, by contrast, adopt an explicit functional form for the mass distribution (typically power laws with superimposed Gaussian peaks) and jointly fit its hyperparameters with cosmology \citep{Farah_popcosmo, M21_popcosmo, will_forecast}. Parametric models can offer more statistical leverage per event and clearer physical interpretability of the recovered hyperparameters than their non-parametric counterparts. This comes at the cost of potential systematic biases; a mismatch between the assumed and true shape of the mass spectrum can itself masquerade as, or mask, genuine redshift evolution.
For the same BBH sample, \citet{cosmo_fit_TC4} find $H_0=78^{+93}_{-33}\,\kmsMpc$ with a power law plus one Gaussian peak and $H_0=66^{+48}_{-32}\,\kmsMpc$ with a broken power law plus two Gaussian peaks.
These constraints are consistent with, though less precise than, electromagnetic measurements. 
Using spectral sirens alone and including all compact binary types, the LVK collaboration finds $H_0 = 70.1^{+15.1}_{-13.3}\,\kmsMpc$ with GWTC-5 \citep{GWTC5_cosmo} and $H_0 = 68.7^{+12.2}_{-12.1}\,\kmsMpc$ with GWTC-6 \citep{GWCT6_cosmo}; using only BBHs in GWTC-5, they find $H_0=71.0^{+21.0}_{-17.5}\,\kmsMpc$ \citep{GWTC5_cosmo}.

Neither type of analysis, however, allows the BBH mass distribution shape to evolve with redshift. This is an important limitation because population features are not necessarily constant over cosmic time: for example, a peak near $35\, M_\odot$ at low redshift may shift in location, width, or amplitude at higher redshift \citep{pop_of_z}. Neglecting such evolution when it is present can bias spectral-siren measurements of $H_0$ 
\citep{Mukherjee22, evo_bias}, as well as other model parameters \citep{blind_dat1, blind_dat2}. 
However, including redshift evolution in the shape of the mass distribution does not preclude robust cosmological inference. \citet{Ezquiaga} demonstrate that degeneracies between population and cosmological parameters can, in principle, be broken using piecewise power-law population models, provided that population features do not \emph{all} evolve in a way that exactly mimics changes in $H_0$.

Recent studies have investigated whether current gravitational-wave observations can distinguish population evolution from cosmological effects.
Analyses of GWTC-3 report mixed results.
Some parametric and nonparametric analyses find indications of redshift evolution of the BBH mass distribution \citep{Karathanasis23, massevo}, whereas a separate parametric analysis finds no evidence for it \citep{Lalleman25}.
Using only O3 data, \citet{Gennari25} likewise find no evidence for evolution, although they cannot rule it out.
\citet{NF_spect} use normalizing flows trained on an evolving BBH population to analyze GWTC-4.
Using GWTC-3 and GWTC-4, \citet{Afroz26} find tentative evidence for evolution at masses $\gtrsim 50\,M_\odot$.
With GWTC-5, \citet{TC5_evo} find a weak indication of a mass--redshift correlation in one of five models, but Bayesian model comparison favors independence.
They report little effect on the inferred value of $H_0$.

Here we take a complementary approach to these largely agnostic modeling techniques, adopting the physically motivated, explicitly redshift-dependent mass model developed in \citet{pop_model}. The model describes the feature near $35\,M_\odot$ in terms of an underlying stellar mass distribution, linking the location and shape of the feature through a common physical model that could, in principle, help break degeneracies with cosmology. We use this model to investigate how degeneracies between cosmology and redshift evolution in the BBH mass distribution affect $H_0$ inference, and whether a stationary (non-evolving) feature can anchor that inference. 
We fit the astrophysical population jointly with the cosmological parameters for BBH data from GWTC-5, collected through the second part of LVK's fourth Observing Run \citep[O4b;][]{GWTC5}.%
\footnote{GWTC-6 was released late in the preparation of this manuscript. Cosmological results do not differ significantly between GWTC-5 and GWTC-6.}
 We then use simulated datasets to forecast the precision with which our method can constrain $H_0$, the matter density parameter $\Omega_m$, and the dark energy equation-of-state parameter $w$ for detector networks representative of $\sim$2030 and 2040, including next-generation facilities such as Cosmic Explorer \citep{cosmic_explorer, GWFAST}. Across these analyses, we assess how assumptions about the intrinsic BBH mass distribution, particularly the redshift evolution of its features, affect the accuracy and precision of cosmological constraints.

The remainder of this paper is organized as follows. In Sec.~\ref{sec:methods}, we describe the population model and hierarchical inference framework. In Sec.~\ref{sec:results}, we present results from the GWTC-5 and simulated dataset analyses, examining how different assumptions about mass-spectrum evolution affect cosmological inference. In Sec.~\ref{sec: discussion}, we discuss the implications of these results for current and future GW cosmology.

\section{Methods} \label{sec:methods}

We first briefly describe the BBH population model and hierarchical inference framework, with more details in Appendices \ref{app:model} and \ref{app:LL}. The full implementation is available online \citep{gw_pop_cosmo_inference}.
Next, we introduce the LVK data products used in our analysis. Finally, we describe the procedure used to generate simulated catalogs, which allows us to investigate the impact of different population and cosmological assumptions on parameter recovery.

\subsection{Population Model} \label{subsec:pop_model}

\begin{figure*}
    \centering
    \includegraphics[width=0.75\linewidth]{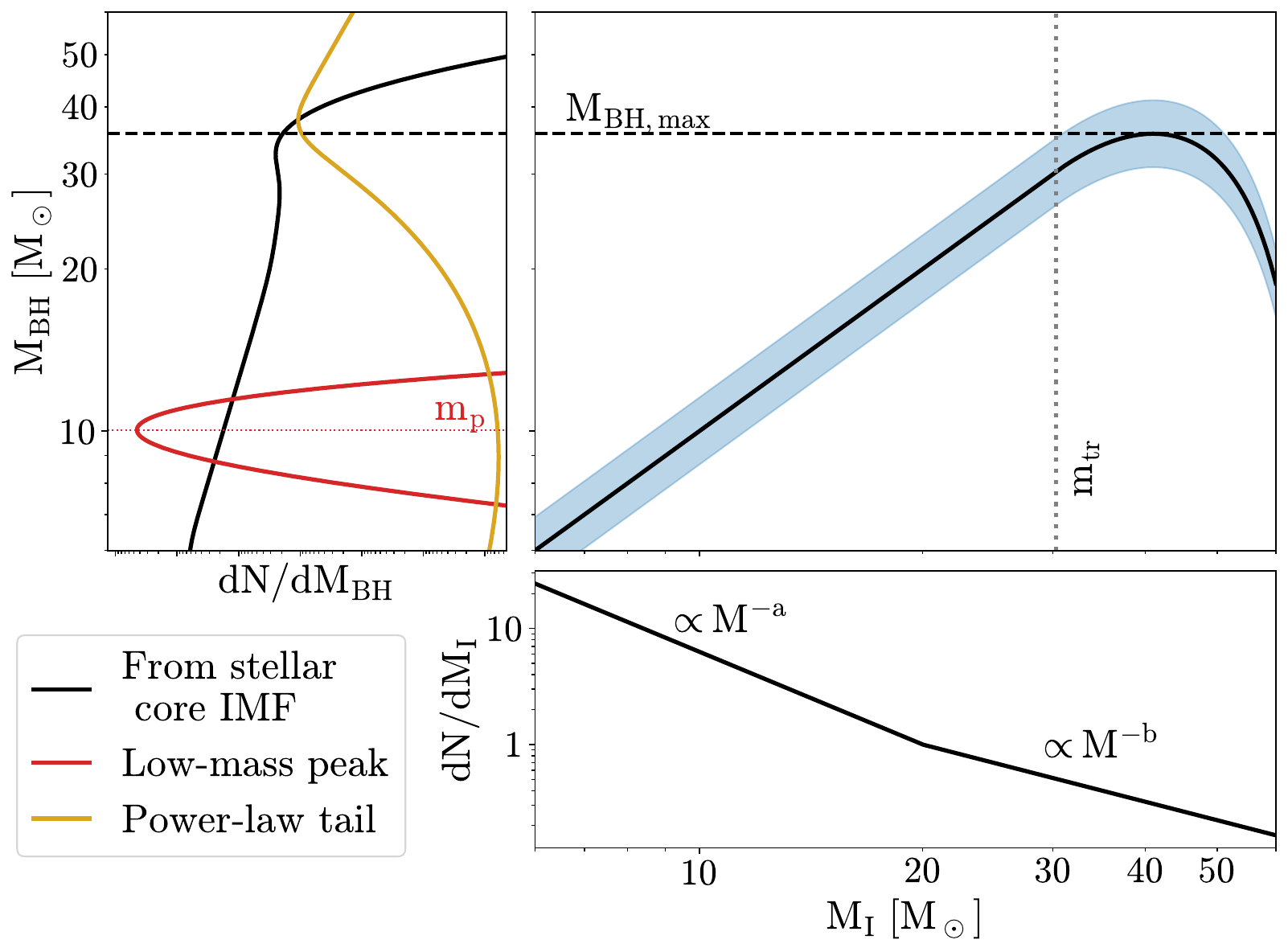}
    \caption{Schematic representation of our BBH mass model, as in Figure 1 of \cite{pop_model}. The initial mass function (IMF) of stellar cores, $M_I$, follow a broken power law, controlled by exponents $a$ and $b$. Mass loss in the mapping from stellar cores to BH masses begins at $m_{\text{tr}}$ and the amount of loss is controlled by the difference between this parameter and $M_{\text{BH, max}}$. The intrinsic scatter in the mapping, controlled by parameter $\sigma$, is shown in blue. We show the additional low-mass peak at $m_p$ (added in this work) and high-mass power law tail in the upper left panel.} 
    \label{fig:mergers}
\end{figure*}

We adapt our BBH population model from that in \cite{pop_model}, which maps an initial carbon-oxygen stellar core mass ($M_I$) to a resulting black hole (BH) mass, following numerical simulations of stellar collapse \citep[e.g.,][]{PPISN2}.
Originally, this model was intended to study the astrophysical origins of the peak near $35\,M_\odot$ \citep{mid30scrisis}.
The model is agnostic to the physical cause of features in this mapping. For example, if BH formation depends nonmonotonically on core mass, as in the compactness-peak scenario \citep{Compactness_peaks}, this can imprint a peak in the BH mass distribution. Turnovers and flattening in the mapping can also arise from pulsational pair instability \citep{PPISN1, PPISN2, PPISN3}, stellar winds \citep{winds1, winds2, winds3, HE_flat_winds}, and stable mass transfer \citep{stable_23, stable_26}.

The stellar core mass function is modeled as a broken power law and maps identically to BH masses at low masses. At a transition value of $M_I=m_{\text{tr}}$, the relationship becomes quadratic, with mass loss in the mapping. This produces a peak in the BH mass distribution near $M_{\text{BH, max}}$, with a height controlled by $m_{\text{tr}}-M_{\text{BH,max}}$. We allow the location of this feature to evolve with redshift through the parameter $\dot{m}_{\text{tr}} \equiv (d m_{\text{tr}}/dz)_{z=0}$. We allow for scatter around the mapping with a Gaussian spread $\sigma$ in $\ln m$ and include a high-mass power-law tail to capture possible higher-generation mergers. We show these relationships in \autoref{fig:mergers}.

Although the model from \citet{pop_model} provided an adequate description of the GWTC-3 BBH population, the larger GWTC-5 catalog strengthens the evidence for a low-mass peak near \(10\,M_\odot\) (see  \autoref{subsec: GWTC5}). The original model included only a power law at low masses, which cannot flexibly capture this feature without distorting other parts of the mass distribution. We therefore extend the model by introducing an additional Gaussian peak at low masses. This Gaussian peak is parameterized by its location $m_p$, width $\sigma_{\text{low}}$, and coefficient $f_{\text{low}}$ relative to the core-mapping component in \autoref{eq:pimass}. Throughout this work, we adopt a prior on the peak location $m_p \sim \mathcal{N}_{[5, 15]}(\mu=9, \sigma=2)$,
which keeps this a distinct peak from the higher mass peak near $m_\text{tr}$. Here, $\mathcal{N}_{[a,b]}(\mu, \sigma)$ denotes a normal distribution truncated to the range $[a,b]$ with mean $\mu$ and standard deviation $\sigma$. 

We also allow this peak to evolve with redshift in the same manner as $m_{\rm tr}$. We define $\dot{m}_{\text{low}}$ by 
\begin{equation}
    m_p(z)=m_p(z=0) + \dot{m}_{\text{low}}\left( 1-\frac{1}{1+z}\right).
\end{equation}
We fix $\dot{m}_{\text{low}}=0$ unless stated otherwise. 

Following the LVK \textsc{Default} BBH analysis \citep{GWTC4_pop, GWTC5_rates}, we model the mass ratio at fixed primary mass with a tapered power law,
\begin{subequations}\label{eq:q_pair}
    \begin{equation}
        \frac{dN}{dm_1\,dm_2} \propto p(m_1)\,\frac{p(q\mid m_1)}{m_1}\, , \label{eq:q_pair_joint}
    \end{equation}
    \begin{equation}
        p(q\mid m_1) \propto q^\beta\,\mathcal{S}(qm_1)\, , \label{eq:q_pair_conditional}
    \end{equation}
\end{subequations}
where $q=m_2/m_1$ and $\mathcal{S}$ is the low-mass window defined in Appendix~\ref{app:model}. We normalize $p(q\mid m_1)$ over $0<q\leq 1$ at each $m_1$.

In our analysis of GWTC-5, we also consider the total-mass pairing prescription assumed in the \citet{pop_model} model, first developed in \citet{fishbach_pairing}. In this prescription, otherwise independent draws from the component-mass distribution are weighted by the binary total mass, $m_t=m_1+m_2$:
\begin{equation}\label{eq:mt_pair}
    \frac{dN}{dm_1\,dm_2} \propto (m_1+m_2)^\beta\,p(m_1)\,p(m_2).
\end{equation}
Unlike the mass-ratio prescription, this total-mass weighting is not separable in the component masses and can therefore capture correlations between them. Here, $\beta$ is the power-law exponent of the total-mass weighting. We compare the effects of the two pairing prescriptions on the population and cosmological inference in \autoref{sec:results}.

Following \citet{pop_model}, we model the redshift evolution of the merger rate with a dimensionless function $g(z)$ (\autoref{eq:Rz}). It has a low-redshift power-law slope $\lambda$, a break at redshift $z_{\text{peak}}$, and a high-redshift power-law slope $\lambda-\kappa$. The functional form is analogous to the Madau–Dickinson parameterization of the cosmic star-formation rate density \citep{Madau}. It is similar to the rate parameterization in \citet{GWTC5_rates}, but explicitly describes the rate's evolution post-peak, making it suitable for analyses that include higher-redshift events.

Finally, we model the spin distribution independent of the component masses and redshift. The dimensionless spin magnitudes of the two black holes are drawn independently from a common Gaussian truncated to $[0,1]$, with mean $\mu_\chi$ and width $\sigma_\chi$. The spin tilts are modeled as a mixture of two subpopulations: an isotropic component, in which the tilt cosines are uniformly distributed, with mixing fraction $f_{\rm iso}$, and a component in which the cosines of the tilt angles follow a common Gaussian truncated to $[-1,1]$, with mean $\mu_t$ and width $\sigma_t$. The same spin distribution is also assumed in LVK's \textsc{Default} model \citep{GWTC5_rates}.

We perform a joint hierarchical Bayesian analysis of the population and cosmological hyperparameters. The population hyperparameters, $\Lambda_{\text{pop}}$, describe the intrinsic BBH mass distribution and merger rate. We assume a flat $w$CDM cosmology throughout this work, parameterized by $\Lambda_{\text{cosmo}}=\{H_0,w,\Omega_m\}$, which determine the relationship between luminosity distance and redshift and the transformation between source-frame and detector-frame masses. 
We denote the combined set of hyperparameters by $\Lambda=\{\Lambda_{\text{pop}},\Lambda_{\text{cosmo}}\}$. The likelihood for a catalog of $N_{\text{evt}}$ detected events is \citep{Loredo04, selection_effects_gen}
\begin{equation}\label{eq:LL}
\mathcal{L}({d} \mid \Lambda) \propto \frac{K(\Lambda)^{N_{\text{evt}}}e^{-K(\Lambda)}}{\alpha(\Lambda)^{N_{\text{evt}}}} \prod_{i=1}^{N_{\text{evt}}} \int \mathcal{L}(d_i\mid \theta)\,\pi(\theta\mid\Lambda)\, {\rm d}\theta ,
\end{equation}
where $\mathcal{L}(d_i \mid \theta)$ is the likelihood for the $i$th event given its physical parameters $\theta$.
We write $dN/d\theta=\mathcal{R}\,\pi(\theta\mid\Lambda)$, where $\mathcal{R}$ sets the overall merger rate and $\pi$ describes the shape of the population. We fix the normalization of $\pi$ at the reference point defined in Appendix~\ref{app:model}.
The expected number of detections is $K(\Lambda)=\mathcal{R}\,\alpha(\Lambda)$, where $\alpha(\Lambda)$ is the integral of $\pi$ weighted by the detection probability.

We evaluate the integral for each event by importance reweighting its parameter estimation (PE) posterior samples and estimate $\alpha(\Lambda)$ using an injection set \citep{Farr_neff, Tiwari, neff2}. In practice, we analytically marginalize over the overall merger rate with a log-uniform prior. We sample the population and cosmological hyperparameters using the No-U-Turn Sampler (NUTS) of \citet{NUTS} as implemented in \textsc{numpyro} \citep{numpyro}.

\subsection{LVK Data} \label{subsect:LVK}

We use the same sample of 259 BBH mergers through O4b as the LVK GWTC-5 population analysis \citep{GWTC5_rates, zenodo_GWTC3, zenodo_GWTC4, zenodo_GWTC5}.
The sample excludes GW190814 \citep{LIGO_GWTC3_mergers} and contains only events with a false-alarm rate (FAR) below $1\,\mathrm{yr}^{-1}$.
For each event, we use the publicly released PE posterior samples \citep{GWTC2, GWTC3, GWTC4, GWTC5}.

To account for selection effects, we use the cumulative LVK injection set through O4b \citep{sel_inj, CBC_GWTC5, zenodo_inj5}.
For O1 and O2, we retain injections with a semianalytic network signal-to-noise ratio (SNR) above 10. For O3 through O4b, we retain injections with a FAR below $1\,\mathrm{yr}^{-1}$ in at least one search.
In all runs, we also require the injected source-frame secondary mass to exceed $2.5\,M_\odot$. This approximates the cut on the posterior median of $m_2$ for observed events.
We estimate the selection factor $\alpha(\Lambda)$ in Equation~\eqref{eq:LL} by reweighting the retained injections under the population model \citep[see Appendix~\ref{app:LL} and][]{selection_effects_GW}.

\subsection{Synthetic data}

To project future measurements, we next generate a self-consistent mock catalog following \cite{Roy25, pop_of_z, Farah_popcosmo}. We summarize the procedure below and provide further implementation details in \autoref{app:PE}.

We generate catalogs by drawing component masses and redshifts jointly from a reference population model based on our GWTC-5 results, assuming a fiducial cosmology. Unless stated otherwise, we take $\{H_0,w,\Omega_m\} = \{67.4 \text{ km s}^{-1}\text{ Mpc}^{-1},-1 ,0.315 \}$, consistent with \citep{planck_18} constraints. We do not include spins in our simulated data since we do not find spins to significantly affect our cosmology measurement in GWTC-5 (see \autoref{subsec: GWTC5}). We assign each event a luminosity distance and a projection factor $\Theta$ (\autoref{eq:FC}), then calculate its expected SNR under one of two detector configurations. Our O5-like catalogs assume a three-detector network at A$+$ design sensitivity \citep{asharp},
while our 2040-like catalogs assume a two-detector network with Cosmic Explorer sensitivity \citep{cosmic_explorer_sensitivity}. We use an SNR threshold to determine detectability, implicitly assuming Gaussian detector noise.

For detected events, we generate observed parameters by perturbing the true source parameters and assign measurement uncertainties using empirically calibrated relationships with SNR. We also impose additional selection cuts to avoid introducing artificial sources of information into the cosmological inference. In particular, we apply a smooth selection cut on both observed source-frame component masses to suppress information from the intrinsic minimum black hole mass which is fixed in our model. For CE only, we also require $z_{\text{obs}}<15$. Beyond this point, the astrophysical source populations are too poorly understood to determine which populations, if any, should be included in the model.

For each target catalog, we generate a larger set of events and use the detected events to construct the mock observed catalog and the remaining events as selection samples. 
For each detected event, we generate mock PE samples given the \textit{observed} detector-frame chirp mass, mass ratio, sky projection factor $\Theta$, and SNR. We infer the luminosity distance from the sampled values of all four quantities (see Appendix \ref{subsec:PE_real}).
This method implicitly assumes that covariances between variables have a negligible effect on the resulting hyperparameter posteriors.

We perform our population analysis on the event PE samples and selection samples as we do with the real GWTC-5 data. Given that there is a known truth for this mock dataset, we can explore how recovered parameters are affected by assuming different cosmologies and mass distributions.

\section{Results}\label{sec:results}
We present the results of our analysis on real and simulated datasets below. The resulting posteriors are publicly available on Zenodo \citep{posteriors}.

\subsection{GWTC-5 Analyses}\label{subsec: GWTC5}
We begin by analyzing the GWTC-5 BBH catalog to test whether our population model and inference framework can adequately reproduce the observed BBH population. While we do perform inference on the Hubble constant, our primary goal in this section is to validate the population assumptions underlying our cosmological inference, rather than to obtain informative constraints on cosmological parameters.

\begin{figure*}
    \centering
    \includegraphics[width=0.98\linewidth]{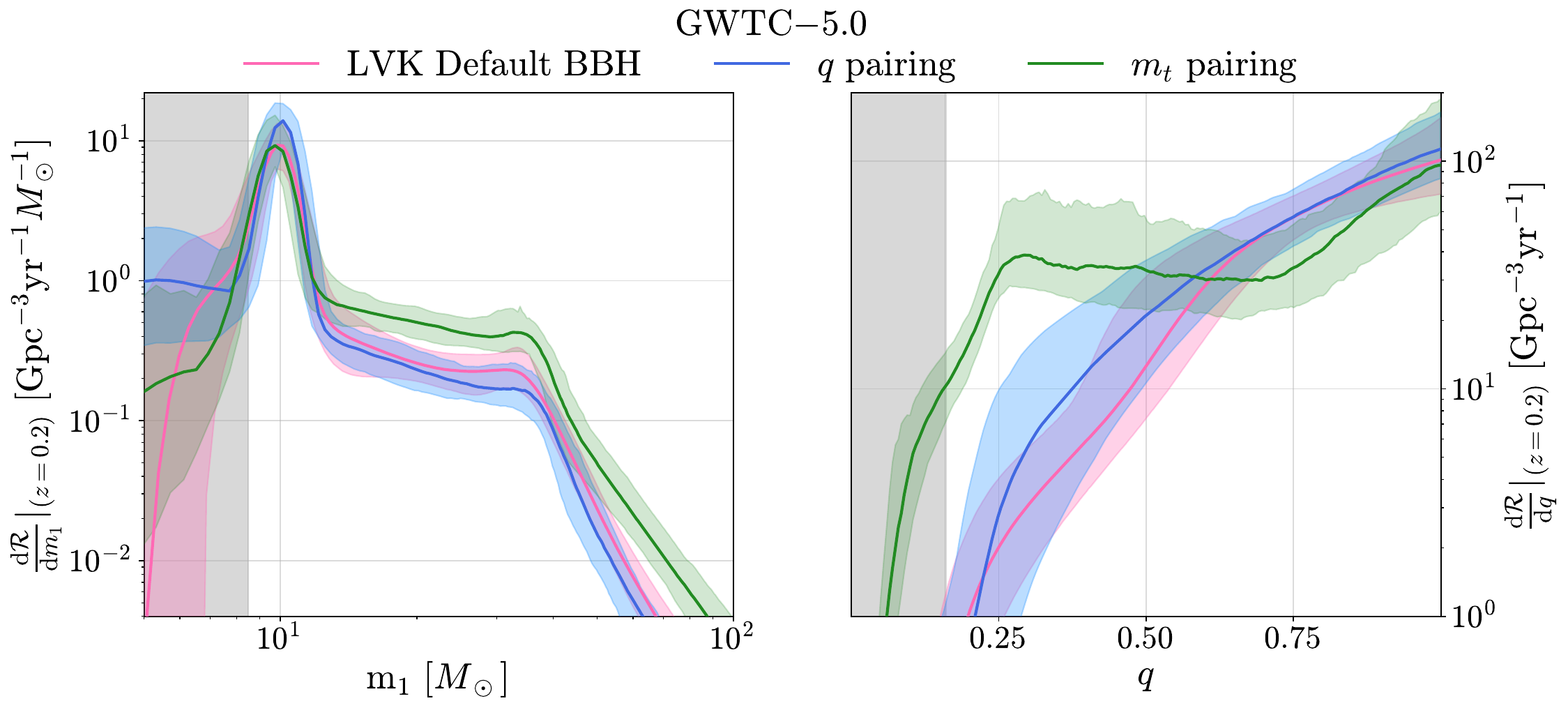}
    \caption{Posterior predictive distributions of our model (blue and green) with GWTC-5 data, as compared to the LVK Default BBH model (pink; \citealt{GWTC5_rates}), in primary mass (left) and mass ratio (right). Solid lines show the median rates, and shaded bands indicate the $90\%$ credible region. Gray bands indicate regions with $<1\%$ of BBH samples as in \citep{GWTC5_rates}.}
    \label{fig:PPDs}
\end{figure*}

\begin{figure}
    \centering
    \includegraphics[width=0.98\linewidth]{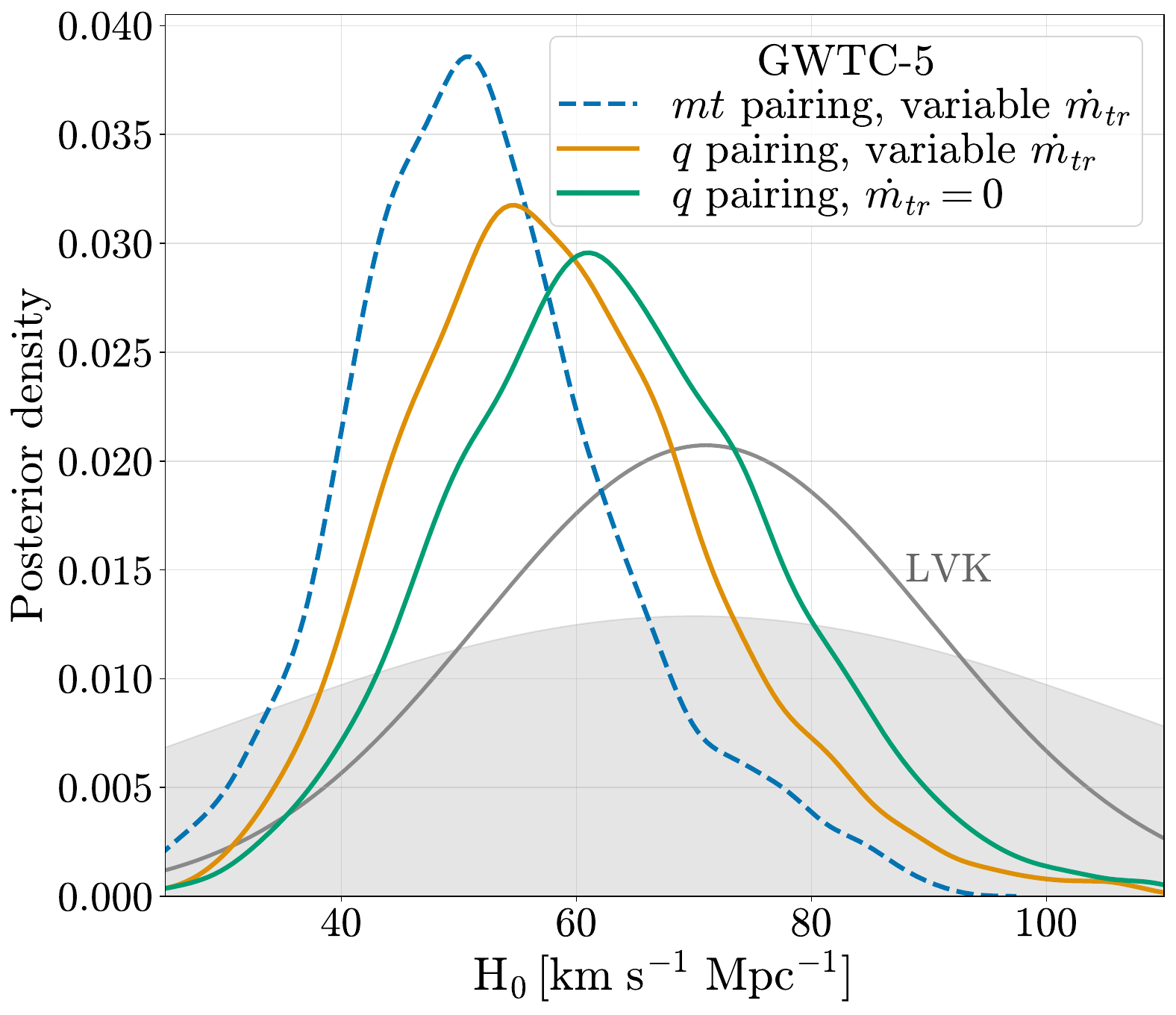}
    \caption{Hubble constant constraints derived from GWTC-5 data using our model assuming the $m_t$-based pairing \autoref{eq:mt_pair} (dashed) or $q$-based pairing \autoref{eq:q_pair} (solid) with redshift evolution (blue, orange) and without (green). We also show the LVK BBH spectral siren result presented in \cite{GWTC5_cosmo} for comparison (unfilled gray). The prior used to infer $H_0$, $\mathcal{N}_{[10, 110]}(\mu=70, \sigma=40)$, is shown shaded in light gray. }
    \label{fig:h0_real}
\end{figure}

We begin with the $q$-based pairing prescription (\autoref{eq:q_pair}). We find that the resulting posterior predictive distributions (PPDs; see \autoref{subsec:PPDs}) in primary mass and mass ratio are consistent with the LVK \textsc{Default} BBH results \citep{GWTC5_rates}, as shown in \autoref{fig:PPDs}. When we instead assume the $m_t$ based pairing (\autoref{eq:mt_pair}), the PPDs differ significantly, particularly at low mass ratios. This difference arises because, under the latter pairing, the low mass peak is comprised of both equal-mass binaries and binaries with one low-mass and one more massive component. Consequently, the inferred population contains fewer low-mass mergers and has higher typical source-frame masses than the $q$-based pairing allows.

The pairing choice also shifts the inferred $H_0$ value since, for a given detector-frame mass, higher source-frame masses correspond to lower inferred redshifts and a lower $H_0$. However, the shift between the two models is only $\sim0.5\sigma$, as shown in \autoref{fig:h0_real}. Our main focus is to produce a model consistent with current LVK analyses which can be used to investigate the origin of the associated cosmological information. We therefore use the $q$ pairing prescription in the remainder of the analysis. However, we emphasize that this choice has a nontrivial effect on the inferred population distribution, and leave a detailed comparison of the physical implications and limitations of different pairing prescriptions to future work. 

\begin{figure}
    \centering
    \includegraphics[width=0.99\linewidth]{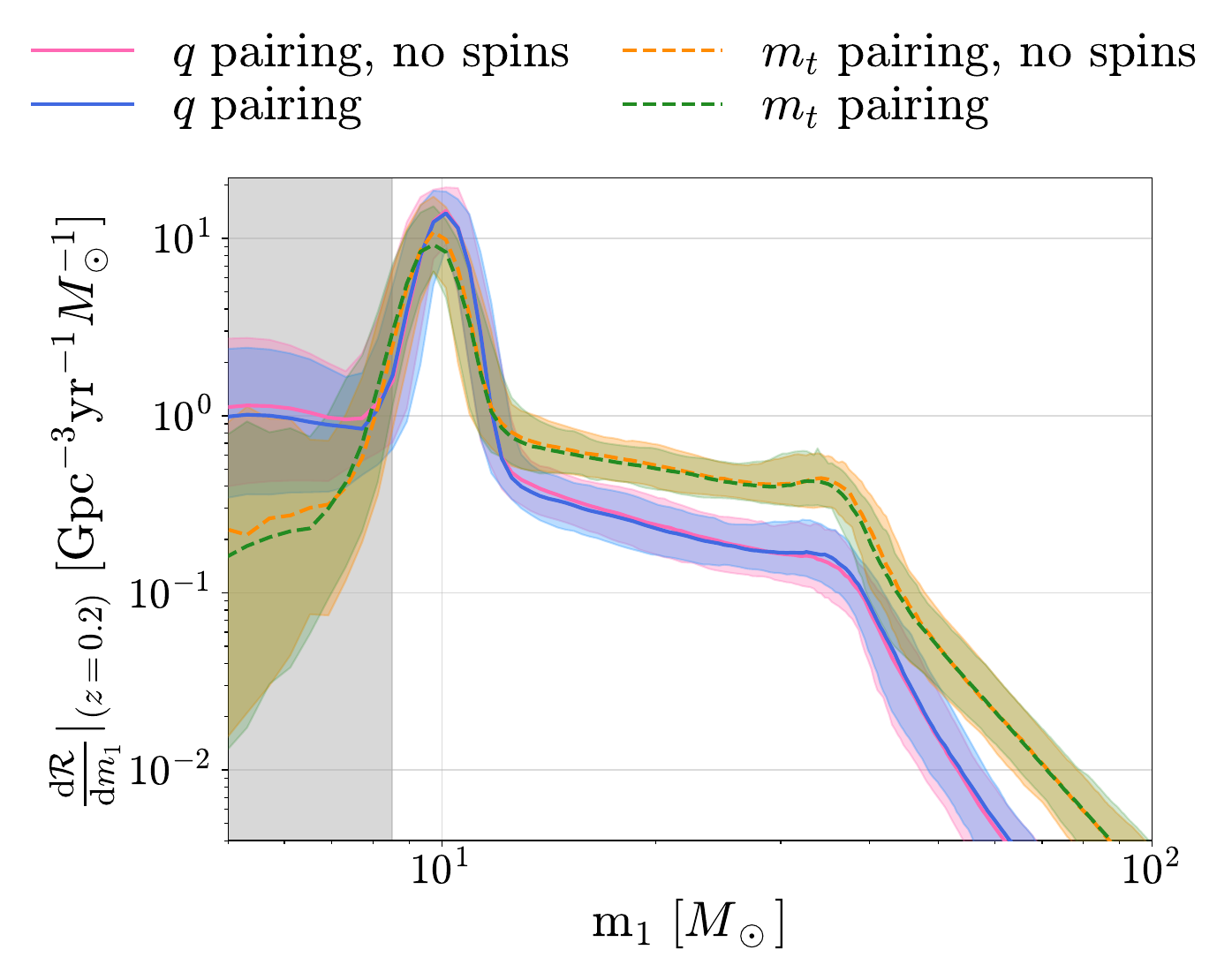}
    \caption{Primary mass posterior predictive distribution under the $m_t$-based pairing (\autoref{eq:mt_pair}, dashed) and $q$-based pairing (\autoref{eq:q_pair}, solid) when including spins in our model (blue, green) and omitting spins (pink, orange). Solid and dashed lines show the median rates, and shaded bands show the $90\%$ credible region. Spin modeling is negligible.}
    \label{fig:spin_PPD}
\end{figure}

We compare analyses with and without spin modeling in \autoref{fig:spin_PPD}. The PPDs of the primary mass and mass ratio are nearly identical between the two cases. To isolate the effect of spins on $H_0$, we use $q$-based pairing (\autoref{eq:q_pair}) and allow $m_{\text{tr}}$ to evolve with redshift in both analyses. The posterior median and symmetric $68\%$ credible interval \citep{posteriors} shift only slightly from $H_0=57.3^{+13.7}_{-11.7}\,\kmsMpc$ with spins to $H_0=55.9^{+14.8}_{-11.2}\,\kmsMpc$ without spins. Since including spins has no meaningful effect on the quantities of interest here, and adds computational cost, we omit them from the simulated data and analyses in \autoref{subsec:runs}.

\begin{table*}
    \centering
    \caption{Fiducial parameter values consistent with our GWTC-5 analysis. The priors shown are adopted throughout this work unless otherwise stated. We denote the truncation bounds of a normal distribution, $a$ and $b$ as $\mathcal{N}_{[a,b]}$. }
    \label{tab:param_vals}
    \renewcommand{\arraystretch}{1.0}
    \setlength{\tabcolsep}{9pt}
    \noindent\makebox[\textwidth][c]{%
    \begin{tabular}{llll}
        \toprule
        Parameter & Fiducial & Description & Prior \\
        \midrule
        $a$ & 2.496 & Low-mass stellar power-law index & $\mathcal{N}_{[-6.0, 6.35]}(2.35, 2)$\\
        $b$ & 2.33 & Intermediate-mass stellar power-law index & $\mathcal{N}_{[-6.0, 5.9]}(1.9, 2)$ \\
        $c$ & 5.32 & High-mass BH slope (second-generation mergers) & $\mathcal{N}_{[0, 8]}(4, 2)$ \\
        $m_{\text{tr}}$ & 32.47 & Turnover mass in stellar-BH mass mapping, in $M_\odot$ & $\mathcal{N}_{[20, 49.1]}(35.0, 5)$\\       
        $M_{\text{BH, max}}$ & 37.81 & Maximum first generation black hole mass, in $M_\odot$ & $m_{\text{tr}}$ + $\mathcal{N}_{[0.5, 7]}(3.0, 2)$\\
        $\sigma$ & 0.058 & Scatter in $\ln m$ about the stellar--BH mass mapping &  $\mathcal{N}_{[0.05, \infty]}(0.1, 0.1)$\\
        $\dot{m}_{\text{tr}}$& $6.508$ & Change in $m_{\text{tr}}$ over cosmic time, in $M_\odot$ & $\mathcal{U}(-25, 25)$ \\
        $r_{\rm PL}$ & 0.337 & Tail height ratio before smoothing (\autoref{eq:tail_weight}) & $\mathrm{LogUniform}(0.01,1)$\\
        \addlinespace
        $\lambda$ & 5.31 & Low-redshift power-law slope of $g(z)$ & $\mathcal{N}_{[-1.3, 6.7]}(2.7, 2.0)$\\
        $\kappa$ & 7.18 & Controls the high-redshift slope $\lambda-\kappa$ of $g(z)$ & $\lambda + \mathcal{N}_{[1, 6.9]}(2.9, 2.0)$\\
        $z_{\text{peak}}$ & 1.08 & Break redshift of $g(z)$ & $\mathcal{N}_{[0, 3.9]}(1.9, 1)$\\
        \addlinespace
        $\beta$ &2.60 & Pairing function exponent & 
        $\mathcal{U}(-4.0, 7.0)$\\
        \addlinespace
        $f_{\rm low}$ & 1.26 & Relative weight of the low-mass Gaussian & $(\sigma_{\rm low}/M_\odot)\,\mathrm{LogUniform}(0.001,4)$ \\
        $\sigma_{\text{low}}$ & 0.6 & Width of low-mass peak, in $M_\odot$ & $\mathcal{N}_{[0.5, 3]}(1.5, 1)$\\
        $m_p$ & 9.79 & Low-mass peak location, in $M_\odot$ & $\mathcal{N}_{[5, 15]}(9, 2)$\\
        \addlinespace
        $H_0$ & $67.4$ & Hubble constant in \kmsMpc & $\mathcal{N}_{[10, 110]}(70, 40)$ \\
        $\Omega_m h^2$ & $0.1431$ & Physical matter density & $\mathcal{N}_{[0.02, 0.4]}(0.143, 0.05)$ \\
        $w$ & $-1$ & Dark energy equation-of-state parameter & $\mathcal{U}(-2, -0.3)$ \\
        \bottomrule
    \end{tabular}
    }\par
    \smallskip
    \begin{minipage}{\textwidth}
        \footnotesize
        \textsc{Note}---We quote $m_{\text{tr}}$ at $z=0$ but impose its prior at $z=0.75$.
        The listed priors on $\dot{m}_{\text{tr}}$ and $\sigma_{\text{low}}$ apply when fitted in the O5 and CE forecasts.
        For GWTC-5, we use $\sigma_{\text{low}}\sim\mathcal{N}_{[0.5,5]}(3,2)$ and, for evolving models, $\dot{m}_{\text{tr}}\sim\mathcal{U}(-15,15)$.
        Here, $h\equiv H_0/(100\,\kmsMpc)$. We fix $\Omega_m=0.315$ and $w=-1$ except in the CE forecasts that vary all three cosmological parameters.
    \end{minipage}
\end{table*}

Allowing $m_{\text{tr}}$ to evolve with redshift produces only a modest change in the inferred Hubble constant. We include spins in both analyses and quote posterior medians and symmetric $68\%$ credible intervals. For the non-evolving model, we find $H_0=62.5^{+14.5}_{-13.0}\,\kmsMpc$. For the evolving model, we find $H_0=57.3^{+13.7}_{-11.7}\,\kmsMpc$ and $\dot{m}_{\text{tr}}=6.4^{+5.6}_{-7.9}\,M_\odot$. The data mildly favor positive evolution in the turnover mass, but the credible interval for $\dot{m}_{\text{tr}}$ includes zero.

\subsection{Simulated Results} \label{subsec:runs}
To simulate a realistic BBH population, we begin with the fiducial values in \autoref{tab:param_vals}, consistent with our GWTC-5 analysis using $q$-based pairing and omitting spins.
Going forward, we simulate populations using these values with two exceptions.
First, the small width of the low-mass Gaussian peak, $\sigma_{\text{low}}$, may pose problems for numerical stability. As the sampler explores values near zero, the accuracy of the Monte Carlo integrals degrades severely \citep{Farr_neff, neff2}.%
\footnote{The fact that our ability to probe the width of the low-mass peak is limited by sampling variance can be gleaned from Figure 15 of \citet{GWTC5_rates}.}
To prevent this, we simulate populations with $\sigma_{\text{low}}=1.5\, M_\odot$.
Second, we explore evolving ($\dot{m}_{\text{tr}}=10\,M_\odot$) and non-evolving ($\dot{m}_{\text{tr}}=0$) populations. Both values of $\dot{m}_{\text{tr}}$ lie within the symmetric $68\%$ credible interval from our GWTC-5 analysis (\autoref{subsec: GWTC5}).

For our O5-like scenario, we assume five years of observations at A$+$ design sensitivity \citep{LVK_sens_time}, yielding a catalog of 9,000 events. For CE, we assume $3\times10^5$ detections over five years, a rate comparable to that considered by \citet{cosmo_rev}. Due to computational limitations, we use 9,000 events for the CE runs, corresponding to approximately two months of observations at our assumed rate, and scale the uncertainties by $\sqrt{9000/n_{\text{evt}}}$. For each cosmological parameter varied in the O5 and CE forecasts, we define the fractional uncertainty as half the width of the central $68\%$ credible interval (16th to 84th percentiles) divided by the absolute value of the posterior median.

\subsubsection{Simulated Results: End of Observing Run 5}

\begin{figure*}
    \centering
    \includegraphics[width=0.83\linewidth]{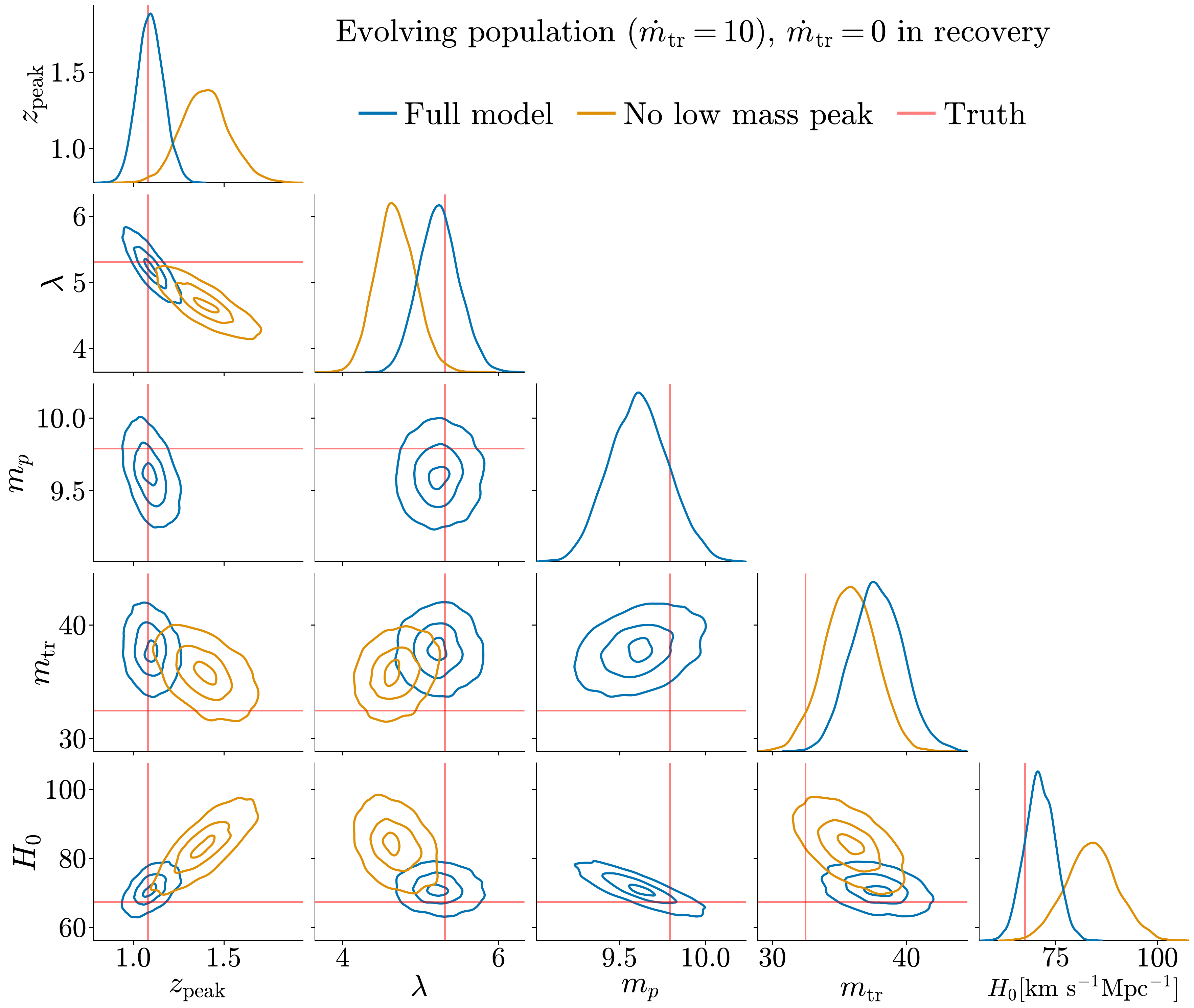}
    \caption{Selected hyperparameter posteriors using the end-of-O5-like catalog for simulated populations assuming no mass function evolution with redshift in recovery ($\dot{m}_{\text{tr}}=0$), despite the truth being $\dot{m}_{\text{tr}}=10M_\odot$. We consider populations with (blue) and without (orange) a low-mass peak. In this plot and all other plots in this work, ellipses enclose $10$, $50$, and $90\%$ of the posterior probability mass. True (injected) values are shown in red.} 
    \label{fig:misspc}
\end{figure*}

Beginning with simulated datasets representative of the end of O5, we first investigate whether evolution in the mass distribution affects parameter recovery at this sensitivity level. We take $\dot{m}_{\text{tr}}=10\,M_\odot$, which lies within the symmetric $68\%$ credible interval from GWTC-5, and incorrectly assume no evolution in the recovery ($\dot{m}_{\text{tr}}=0$).

Previous studies have suggested that assuming a non-evolving mass distribution is a reasonable approximation for O5 data \citep[e.g.,][]{Farah_popcosmo}. We find that the impact of this assumption on cosmological inference depends on the presence of a feature assumed to be stationary with redshift. Such a feature provides an anchor for the cosmological inference, breaking degeneracies between the population and cosmological parameters. In our baseline model, the low-mass peak serves this role. We find that neglecting evolution biases the recovery of certain population parameters, most notably $m_{\text{tr}}$, but does not introduce a significant cosmological bias. We also find that the Hubble constant is strongly correlated with the location of the low-mass peak, $m_p$, indicating that this feature drives the cosmological inference (\autoref{fig:misspc}, blue).

To isolate the role of this low-mass feature, which is not known to be stationary \textit{a priori}, we also perform this analysis without the low mass peak, leaving only a power law at low masses. This choice is not intended to suggest that the low-mass peak is absent from the astrophysical population, as the feature is robustly supported by GWTC-5, but rather to examine the consequences of removing the stationary anchor from our model. More generally, the stationary feature can be viewed as a proxy for an independently calibrated mass scale that is relatively insensitive to redshift evolution, such as a feature associated with neutron stars \citep{Roy25}. Without such an anchor, strong degeneracies between the Hubble constant, the redshift-evolution parameters, and $\dot{m}_{\text{tr}}$ substantially degrade the cosmological inference, with the true value of the Hubble constant excluded at ${>}99\%$ credibility (\autoref{fig:misspc}, orange).

\begin{figure*}
    \includegraphics[width=.9\linewidth]{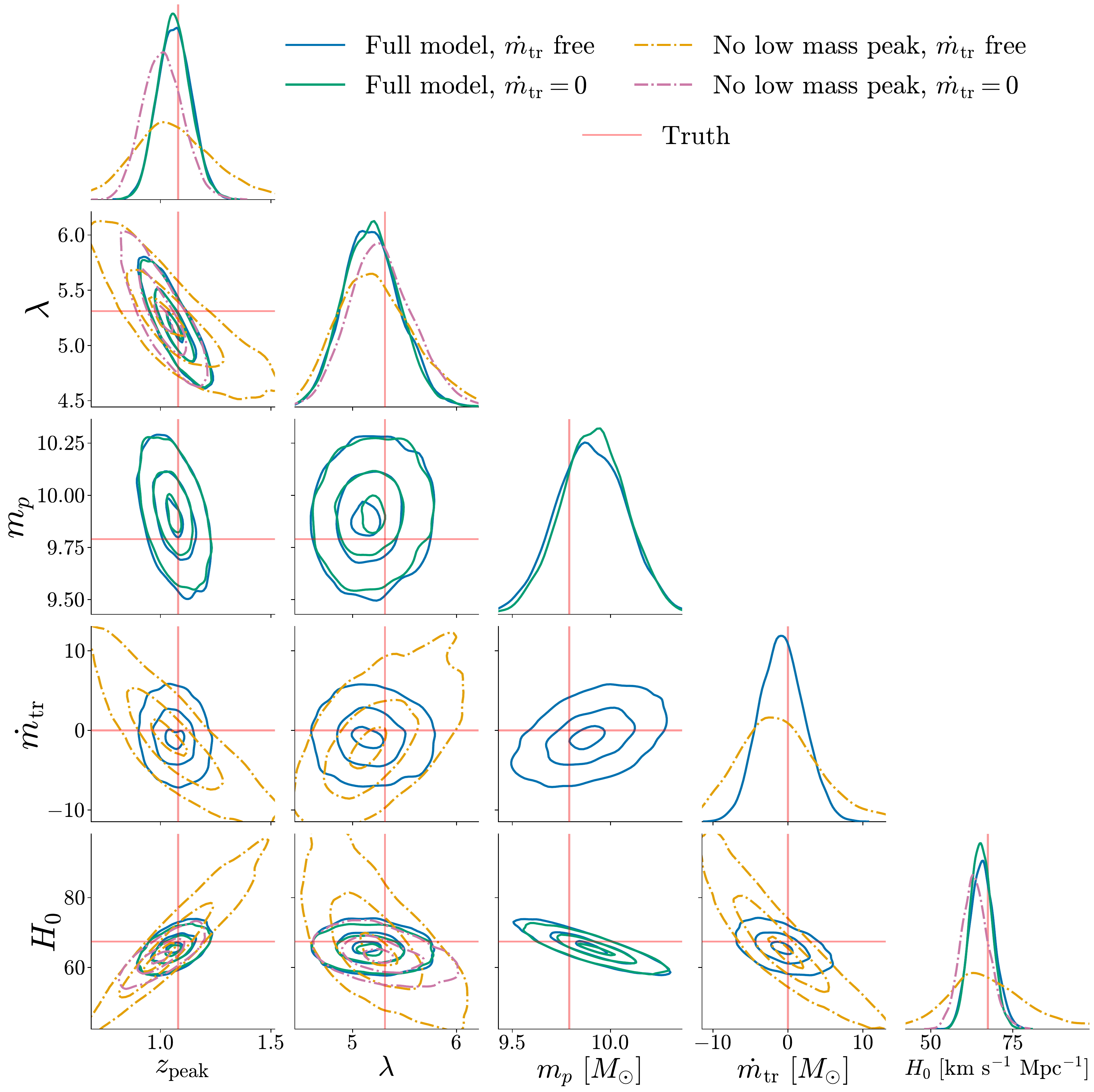}
    \caption{Posterior distributions for selected model parameters and $H_0$ for two population models, both simulating end of O5-like catalogs. We show the results of  fixing $\dot{m}_{\text{tr}}$ to truth and treating it as a free parameter for each population. Models which include the low mass peak are shown in solid lines, whereas when the low mass peak is removed, the posteriors are shown in dashed lines. }
    \label{fig:bump_nobump}
\end{figure*}

Having established the potential impact of redshift evolution in the mass distribution on cosmological inference, we next allow $\dot{m}_{\text{tr}}$ to vary during parameter recovery. We now adopt a fiducial true value of $\dot{m}_{\text{tr}}=0$ for the injected population, corresponding to no redshift evolution. 
For such a population, we recover $H_0$ with $5.0\%$ precision when $\dot{m}_{\text{tr}}$ is fixed, and with $5.6\%$ precision when it is allowed to vary. In both cases, the cosmological inference hinges on the low-mass peak location, such that allowing $\dot{m}_{\text{tr}}$ to vary has little effect on the precision of the $H_0$ measurement (\autoref{fig:bump_nobump}, blue and green).

Without the low-mass peak, degeneracies between $H_0$, the redshift-evolution parameters, and $\dot{m}_{\text{tr}}$ broaden the cosmological posterior when the high-mass peak is free to evolve (\autoref{fig:bump_nobump}, orange). The fractional uncertainty on $H_0$ is then $17.6\%$, more than three times that obtained with a stationary low-mass peak. This constraint is nevertheless informative relative to the prior, suggesting that cosmology \emph{can} be inferred to some degree, even in the worst-case scenario. Assuming that the high-mass peak is stationary largely breaks these degeneracies and reduces the uncertainty to $6.6\%$ (pink). Thus, either mass feature can anchor the cosmological inference if its location is independent of redshift.

The parameter correlations in \autoref{fig:bump_nobump} help explain the relative precision in $H_0$ for different configurations. When the low-mass peak is included, $H_0$ is most strongly correlated with its location, $m_p$, irrespective of whether evolution in the high-mass peak is allowed. This correlation arises because GW observations measure redshifted masses, $m_{\rm det}=(1+z)\, m_{\rm src}$, leaving the source-frame mass degenerate with redshift for individual events. At the population level, however, the same source-frame mass distribution must describe events across a range of luminosity distances. A change in the assumed cosmology shifts the inferred source-frame masses systematically with distance, such that the peak must move to maintain consistency with the observed distribution. The narrowness of the low-mass peak allows this shift to be tracked more precisely, breaking the mass-redshift degeneracy and providing tight constraints on both $m_p$ and $H_0$ \citep{Taylor12}.

A weaker correlation exists between $H_0$ and $z_{\text{peak}}$, which sets the break in $g(z)$.
Simultaneously increasing both parameters can preserve the inferred luminosity distance of the merger-rate overdensity, allowing the peak to remain at approximately the same observed distance. This correlation is most pronounced when no stationary mass peak is present, as the overdensity can be placed more flexibly in redshift. 

The weakest correlation is between $H_0$ and $\lambda$, the low-redshift power-law index of $g(z)$ (\autoref{eq:Rz}).
At low redshifts, $\lambda$ determines the slope of the merger-rate distribution, so changes in $\lambda$ can partially compensate for changes in the inferred redshift distribution induced by varying $H_0$, producing an anticorrelation between the two parameters. This correlation is most pronounced when the low-mass peak is absent. In this case, the population provides less independent information about redshift at low distances. Including the low-mass peak limits this degeneracy, even when its evolution is allowed, since the feature is primarily observed at low redshifts.

Clearly, the stationary low-mass peak plays a key role in anchoring cosmological inference.
Motivated by this, we next allow it to evolve by letting $\dot{m}_{\text{low}}$ vary in the recovery, while retaining a fixed low-mass peak in the simulated population ($\dot{m}_{\text{low}}=0$).

\begin{figure}
    \centering
    \includegraphics[width=0.96\linewidth]{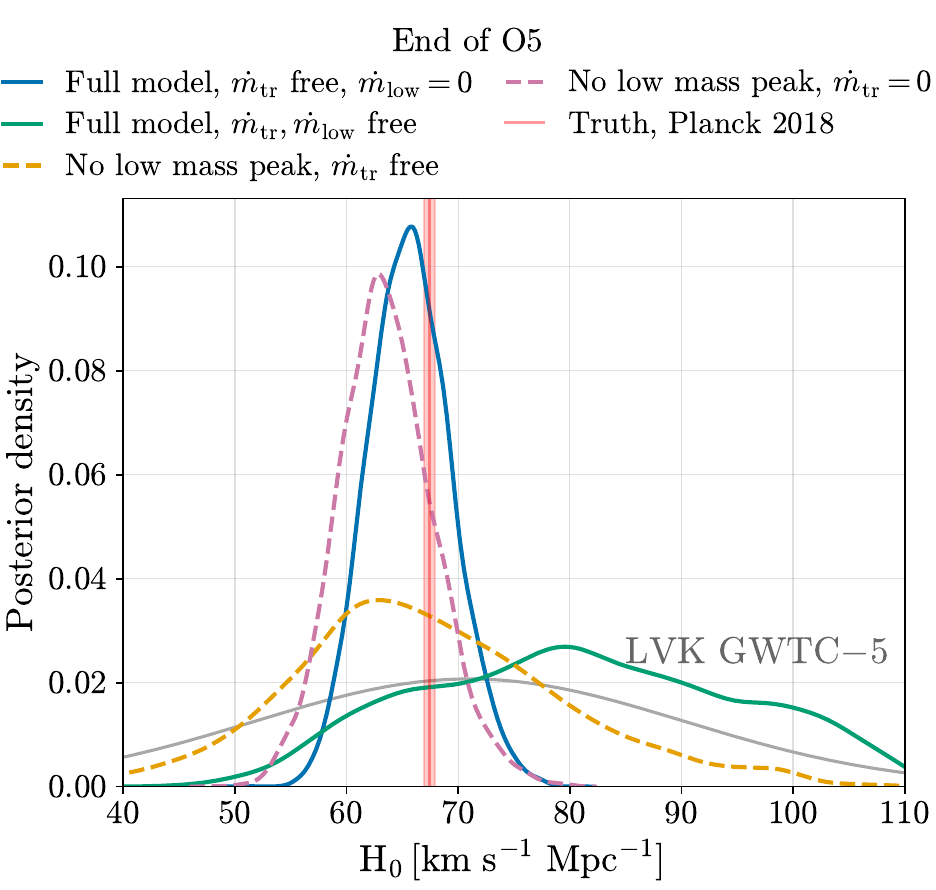}
    \caption{Hubble parameter constraints using end of O5-like data for various population models. We also show the BBH spectral siren constraint derived from GWTC-5 data in \cite{GWTC5_cosmo} for reference. The injected truth is shown in solid red, with the corresponding $1\sigma$ uncertainty from \cite{planck_18} as a shaded band around this value.}
    \label{fig:hubble_O5}
\end{figure}

Allowing both peaks to evolve with redshift yields a fractional uncertainty of $19.6\%$ on $H_0$, compared with $5.0\%$ when both peaks are stationary and $6.6\%$ when only a stationary high-mass peak is present (\autoref{tab:evo_h0}). When the high-mass peak is free to evolve, the precision on $H_0$ is similar whether the low-mass peak is absent or also free to evolve (\autoref{fig:hubble_O5}).

\begin{figure*}
    \includegraphics[width=.9\linewidth]{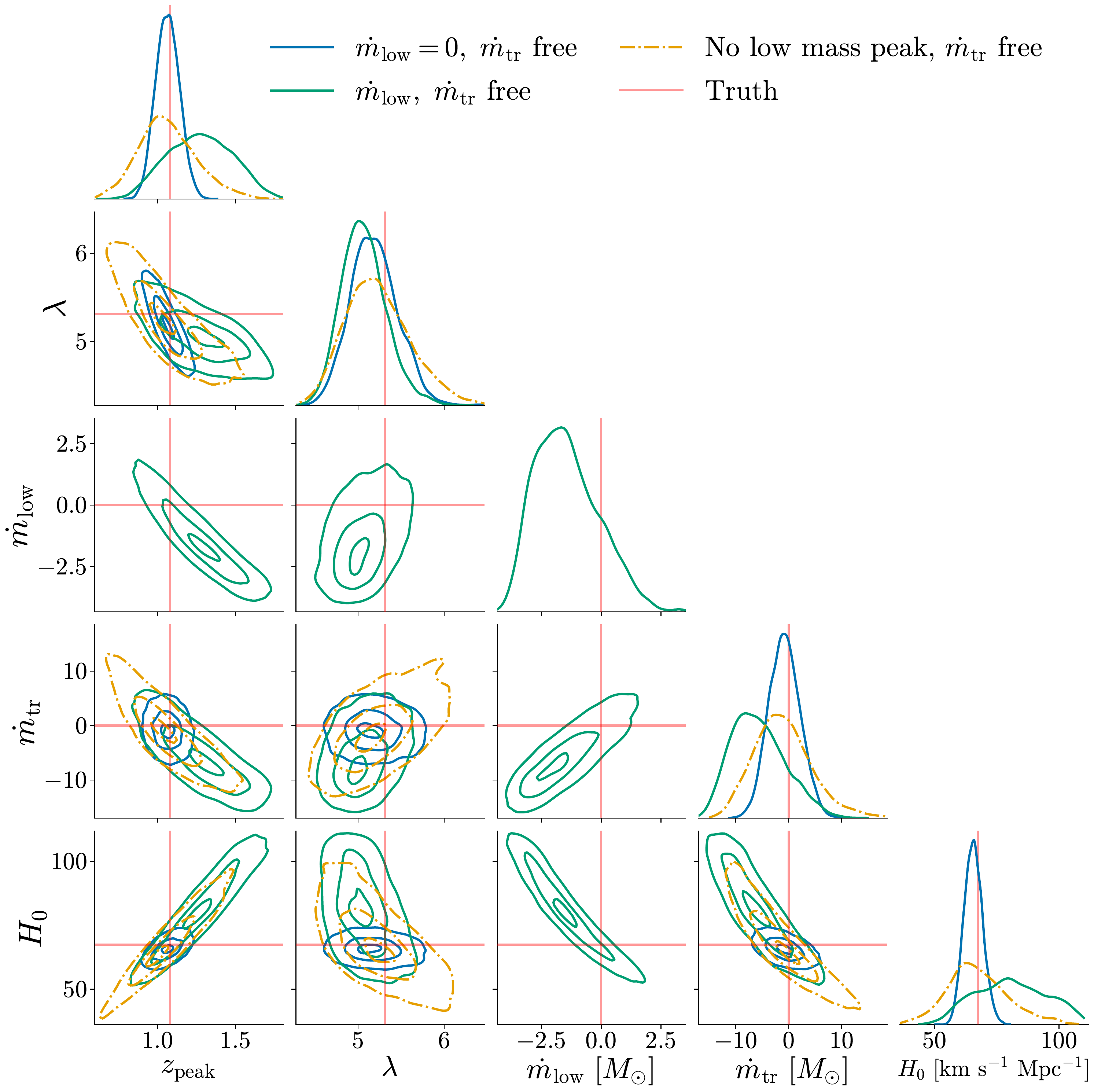}
    \caption{Posterior distributions for selected model parameters and $H_0$ with end of O5-like data. Solid lines indicate that the full model was used, as opposed to the dashed lines, which correspond to models omitting the low mass peak. The posterior for $\dot{m}_{\text{low}}$ is in units of $M_\odot$.}
    \label{fig:two_evo}
\end{figure*}

Additionally, we show a corner plot of selected population and cosmological parameters in \autoref{fig:two_evo}. When the low-mass peak is absent or both peaks are allowed to evolve, we find a correlation between $H_0$ and $\dot{m}_{\text{tr}}$. In these cases, the cosmological inference relies primarily on the high-mass peak, whose location may evolve with redshift: increasing $H_0$ while decreasing $\dot{m}_{\text{tr}}$ can therefore produce a similar distribution of observed masses for events within the peak. Events outside the high-mass peak partially break this degeneracy, allowing $H_0$ to remain measurable, albeit with reduced precision.

\begin{table}[ht]
    \caption{Fractional uncertainties on $H_0$ for O5-like data. We report half the width of the central $68\%$ credible interval divided by the posterior median. ``Stationary'' and ``Evolving'' indicate whether the evolution of each peak is fixed to zero or allowed to vary in the recovery. All peaks present in the simulated populations are stationary. Peaks omitted from both columns are absent from both the simulated population and the recovery model.}
    \label{tab:evo_h0}
    \centering
    \renewcommand{\arraystretch}{1.08}
    \setlength{\tabcolsep}{4pt}
    \begin{tabular*}{\linewidth}{@{}l@{\extracolsep{\fill}}lr@{}}
        \toprule
        Stationary peaks & Evolving peaks & $\Delta H_0/H_0$ (\%) \\
        \midrule
        High and low & --- & 5.0 \\
        \addlinespace
        Low & High & 5.6 \\
        High & --- & 6.6 \\
        \addlinespace
        --- & High & 17.6 \\
        --- & High and low & 19.6 \\
        \bottomrule
    \end{tabular*}\par
\end{table}

When both peaks are free to evolve, we find that $H_0$ is more strongly anticorrelated with $\dot{m}_{\rm low}$ than with $\dot{m}_{\rm tr}$. The narrower width of the low-mass peak allows its location to be determined more precisely, making it more sensitive to redshift-dependent shifts in the inferred source-frame masses.
Despite the limited redshift reach of low-mass binaries, our O5-like catalog yields a central $90\%$ credible interval of $[-3.3, 1.0]\,M_\odot$ for $\dot{m}_{\text{low}}$ under a uniform prior on $[-8, 10]\,M_\odot$.

The similar correlation structures between $H_0$ and the redshift-evolution parameters in the two analyses without a stationary mass peak suggest that the improvement in cosmological inference comes from assuming at least one peak to be redshift-independent, regardless of which peak is chosen.
A stationary peak provides a fixed mass scale against which redshift-dependent shifts in the observed mass distribution can be measured, helping to break degeneracies between cosmological and population parameters and thereby improve constraints on $H_0$. We summarize these results for each analysis in this section in \autoref{tab:evo_h0}.

\subsubsection{Simulated Results: Cosmic Explorer}
We next extend our analysis using the CE sensitivity curve, still using 9k events, representing two months of observing with CE. 

\begin{figure*}
    \includegraphics[width=.95\linewidth]{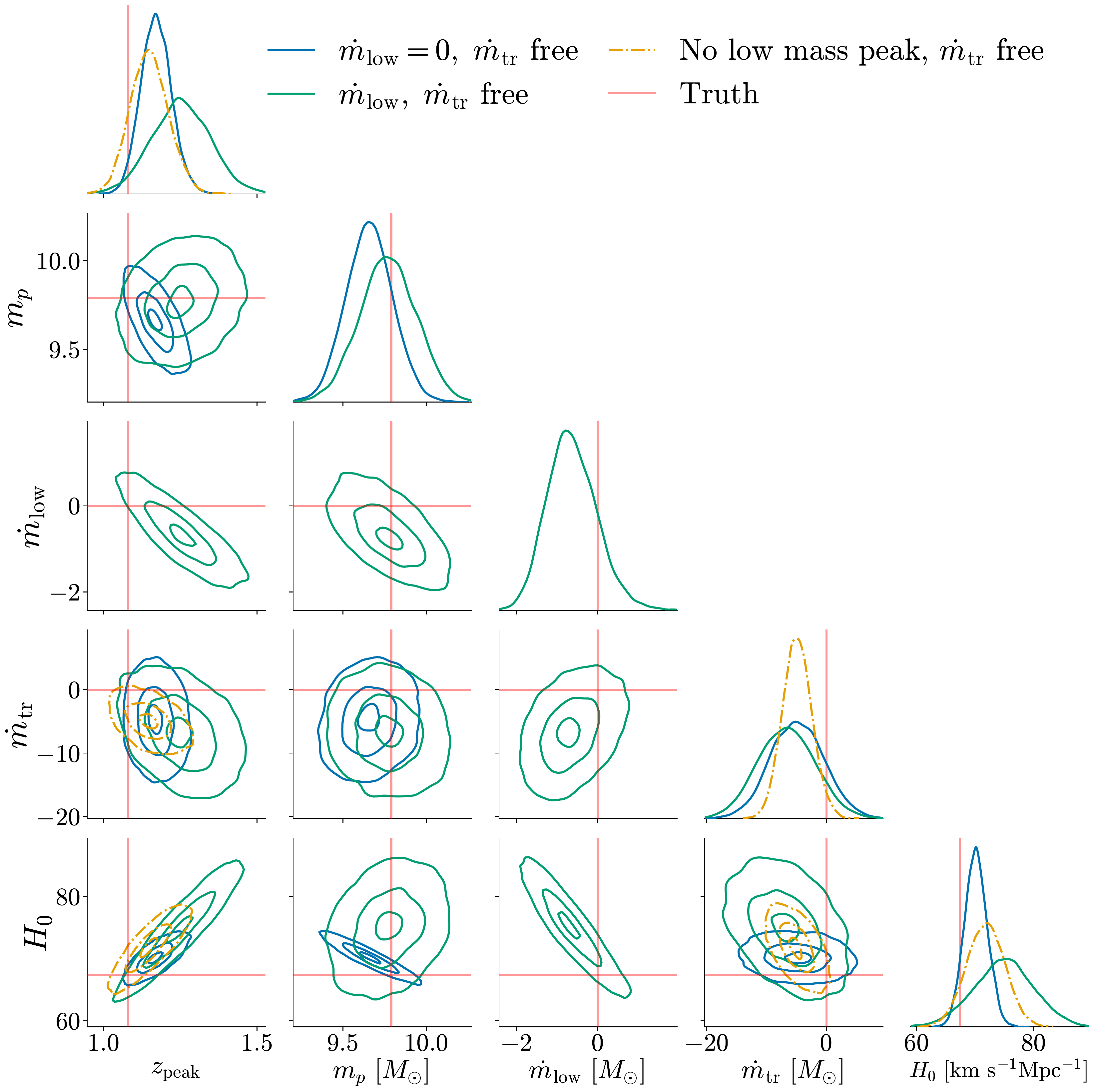}
    \caption{Selected population parameters and $H_0$ posteriors from two months of CE data. Populations which include a low-mass peak are shown in solid lines, and those without in dashed lines. }
    \label{fig:CE_twoevo}
\end{figure*}

In \autoref{fig:CE_twoevo}, we compare the population and cosmological posteriors for three variants of the mass model: 
(i) a stationary low-mass peak with an evolving high-mass feature, $\dot{m}_{\rm low}=0$ and variable $\dot{m}_{\rm tr}$; 
(ii) two evolving mass features, with both $\dot{m}_{\rm low}$ and $\dot{m}_{\rm tr}$ varied; and 
(iii) an evolving high-mass feature with no explicit low-mass peak.  
In all three cases, the constraints on \(H_0\) are tighter than in the corresponding end-of-O5 analyses. In all three CE analyses, \(H_0\) remains strongly correlated with \(z_{\rm peak}\), while its correlation with \(\lambda\) is comparatively weak.

The comparison again highlights the importance of a redshift-independent feature in the mass spectrum. In the fiducial model, the stationary low-mass peak provides an effective anchor for the distance-redshift relation, and the resulting $H_0$ posterior is closely tied to the inferred location of this peak. When the low-mass peak is also allowed to evolve, this anchor is removed and the posteriors broaden substantially. For the separate catalog without a low-mass peak, we obtain a fractional uncertainty on $H_0$ of $4.5\%$, compared with $6.7\%$ when both peaks are free to evolve.

\begin{figure*}
    \includegraphics[width=.95\linewidth]{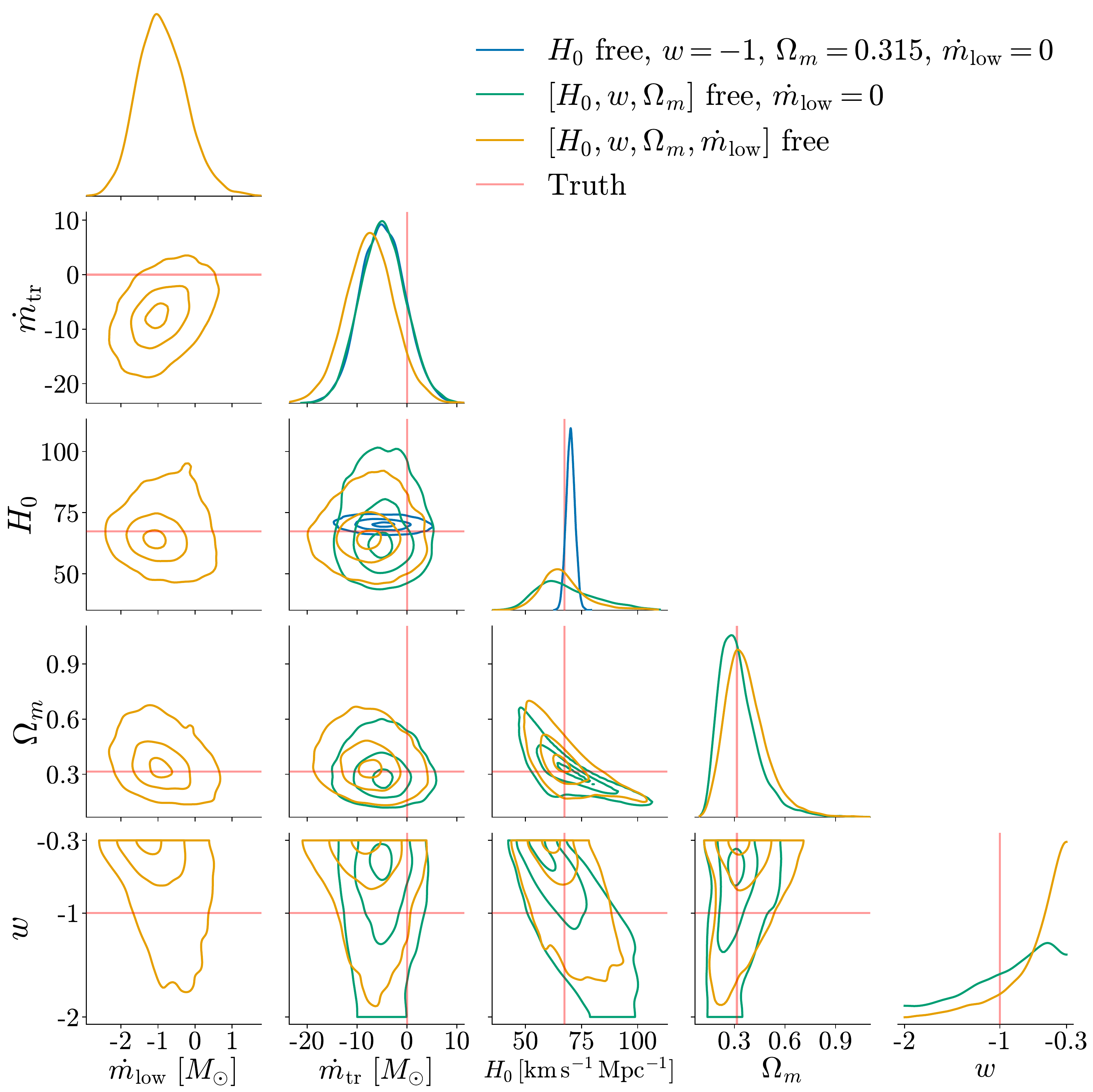}
    \caption{Cosmological and mass evolution parameter posteriors from two months of CE data. All models shown include evolution in the high mass peak location through $\dot{m}_{\rm tr}$, with only one model including evolution in both peaks. The base case shown (blue) varies only the Hubble constant, fixing $[w, \Omega_m]$ to the true values. }
    \label{fig:CE_fullcosmo}
\end{figure*}

Up to this point, we have fixed the background cosmology to $w=-1$ and $\Omega_m=0.315$ in both the mock-data generation and recovery. We next relax this assumption and allow these two parameters, as well as $H_0$, to vary in the recovery of the mock CE catalog. The resulting posteriors are shown in \autoref{fig:CE_fullcosmo}. Although the injected cosmological parameters are recovered, the additional freedom introduces strong parameter correlations, most notably between $H_0$ and $\Omega_m$; on the other hand, $w$ is difficult to constrain with this simulated catalog relative to the prior. As a result, the $H_0$ constraint broadens substantially, from $H_0=70.1^{+1.9}_{-1.9}\,\kmsMpc$ when only $H_0$ is varied to $H_0=66.1^{+16.4}_{-10.5}\,\kmsMpc$ when all three cosmological parameters are allowed to vary. Both results assume a stationary low-mass peak and give the posterior median and symmetric $68\%$ credible interval.

The strong anticorrelation between $H_0$ and $\Omega_m$, as well as the comparatively weak constraint on \(w\), is expected from the sensitivity of spectral sirens to the expansion history at intermediate and high redshifts.
In the late-time universe, i.e., ignoring radiation, the expansion rate is determined by $H(z)^2=H_0^2 \left[\Omega_m(1+z)^3+ (1-\Omega_m)(1+z)^{3(1+w)}\right]$, so that $H_0$ sets the overall distance scale at every redshift,
$\Omega_m$ controls the expansion rate in the matter-dominated regime, and 
$w$ controls the redshift dependence of the dark-energy contribution, which becomes progressively less important at high redshift.
The CE measurement constrains \(H(z)\) most precisely in the matter-dominated epoch ($z\approx2$, Appendix \ref{app:CE_Hz}). In that regime, $H(z)\simeq {H_0\sqrt{\Omega_m}(1+z)^{3/2}}$, such that observations preferentially constrain the combination $H_0\sqrt{\Omega_m}$.
At lower redshifts, the contribution of dark energy to the distance--redshift relation partially breaks this degeneracy, but provides only a weak constraint on \(w\).

We next allow $\dot{m}_{\rm low}$ to vary in addition to the three cosmological parameters and $\dot{m}_{\rm tr}$.
With a stationary low-mass peak, the fractional uncertainties on $w$ and $\Omega_m$ are $57.9\%$ and $34.7\%$, respectively, compared to $66.2\%$ and $32.4\%$ when both peaks are free to evolve.
Allowing both peaks to evolve yields $H_0=65.5^{+10.2}_{-7.7}\,\kmsMpc$. This is comparable to the constraint obtained for a stationary low-mass peak, in contrast to the substantial impact of low-mass peak evolution when only $H_0$ is varied.

For the same 9,000-event CE catalog, the fractional uncertainty in the expansion rate $H(z)$ has a broad minimum near $z=2.1$ when the low-mass peak is stationary. The evolution of the expansion rate, $H(z)$, is well constrained at all redshifts in spite of degeneracies between the different cosmological parameters, with fractional uncertainties ranging from ${\sim}18\%$ to $3\%$ depending on the specific redshift and mass modeling assumptions. Allowing both peaks to evolve more than doubles the uncertainty in $H(2)$, from $3\%$ to $7\%$ (Appendix~\ref{app:CE_Hz}).

\begin{figure}
    \includegraphics[width=.99\linewidth]{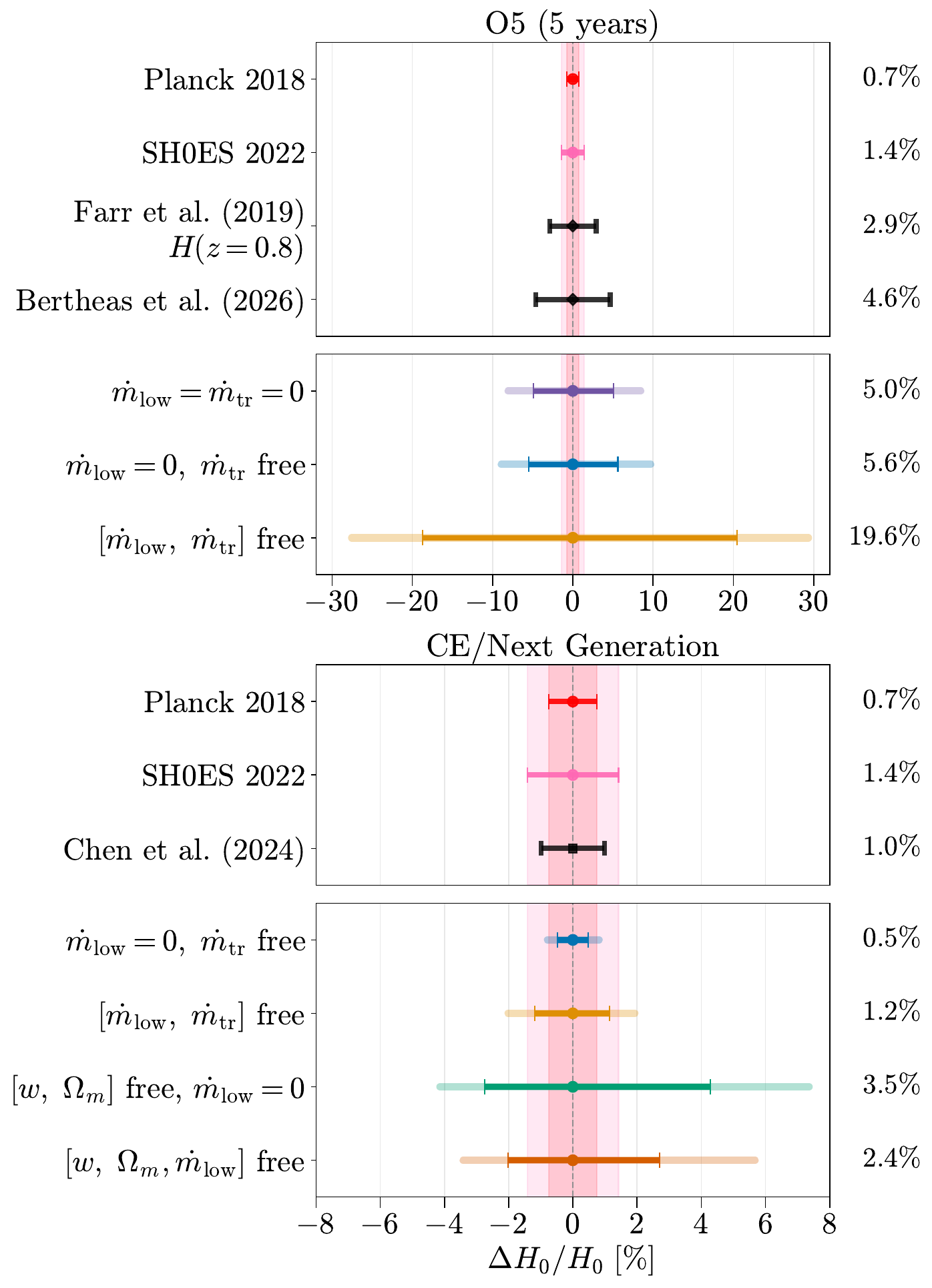}
    \caption{Five-year forecasts for the fractional uncertainty on $H_0$. In each panel, the upper box shows reference values and the lower box shows our forecasts. In the lower boxes, solid and translucent bars span the central $68\%$ and $90\%$ intervals relative to the posterior median. The percentages at right give the half-widths of the $68\%$ intervals. The Planck 2018 and SH0ES (local distance ladder) constraints are from \citet{planck_18} and \citet{SH0ES_2022}, respectively.
    (O5) We simulate a 9,000-event catalog with two stationary peaks. In recovery, we allow neither peak, only the high-mass peak, or both peaks to evolve. All three fits and the stationary forecast shown for \citet{forecast_comp} fix $\Omega_m$ and $w=-1$. We scale their $\sim6\%$ uncertainty by $\sqrt{3/5}$, assuming a constant detection rate (1,500 events in $\sim3$ years, or $\sim2,500$ in five) and $1/\sqrt{n_{\rm evt}}$ scaling. For comparison, \citet{will_forecast} report a $2.9\%$ uncertainty on $H(z=0.8)$ with $\Omega_m$ and $w$ free.
    (CE) All four CE fits allow the high-mass peak to evolve. We scale our forecasts from about two months to five years of observations, corresponding to an increase from 9,000 to $3\times 10^{5}$ events. For comparison, we show the spectral-siren forecast of \citet{cosmo_rev}, who adopt the sensitivity of a 40-km CE detector and allow both $H_0$ and $\Omega_m$ to vary. We rescale their one-year forecast to five years, assuming that uncertainties decrease as the inverse square root of the observing time.}
    \label{fig:hubble_combo}
\end{figure}

\autoref{fig:hubble_combo} compares how allowing the mass peaks to evolve affects five-year $H_0$ forecasts for O5 and CE. To extrapolate the CE results from 9,000 to $3\times10^5$ events, we multiply the fractional uncertainties on $H_0$ by $\sqrt{9000/(3\times10^5)}$, assuming posterior widths shrink as $1/\sqrt{n_{\text{evt}}}$.
In scenarios with a redshift-independent mass feature, five years of CE measurements approach the precision of current electromagnetic constraints from both \citet{planck_18} and \citet{SH0ES_2022}. Even when the low-mass peak is allowed to evolve, the resulting $H_0$ constraint remains close to the precision of \citet{SH0ES_2022}.

However, this conclusion depends on the assumed cosmological model. When we vary $H_0$, $w$, and $\Omega_m$ simultaneously, degeneracies among these parameters broaden the $H_0$ posterior even though $H(z)$ is relatively well constrained. With a stationary low-mass peak, we forecast five-year fractional uncertainties of $3.5\%$ on $H_0$ and $6.0\%$ on $\Omega_m$. When both peaks are free to evolve, the corresponding uncertainties are $2.4\%$ and $5.6\%$, respectively.%
\footnote{Corresponding values for $w$ are $10.0\%$ and $11.5\%$, but they are prior dominated and, therefore, cannot be extrapolated.}
In both cases, the $H_0$ constraint is less precise than those of \citet{SH0ES_2022} and \citet{planck_18}.
Additional features in the mass distribution, particularly at higher redshifts, could provide independent mass scales that help break these degeneracies, potentially improving cosmological constraints.

\section{Discussion}\label{sec: discussion}

We have explored the effects of redshift evolution in a parametric mass model on spectral-siren cosmological inference with current and future detectors.
We find that a single stationary peak in the BBH mass distribution can anchor a spectral-siren measurement of $H_0$ even when the other peak is free to evolve with redshift. Consistent with previous work, we need not know the location of the stationary peak \textit{a priori}: by requiring that its source-frame mass be the same over a range of luminosity distances, we can infer both the peak location and $H_0$.

As \citet{Ezquiaga} pointed out, a change in cosmology rescales all inferred source-frame masses at a given luminosity distance by the same factor. Astrophysical evolution could also change the shape of the mass distribution, allowing us, in principle, to disentangle the two effects. In our model, the mapping from stellar core mass to BH mass links the shape and location of the feature near $35\,M_\odot$ \citep{pop_model}. Even with this restriction, we find that evolution in both peak locations can largely mimic a change in $H_0$.

Assuming a stationary peak near $10\,M_\odot$, we found that the GWTC-5 data was consistent with no evolution of the turnover mass at the $68\%$ credibility. Allowing for this evolution had little effect on $H_0$, as \citet{TC5_evo} also found with a different model for mass--redshift correlations. Interestingly, changing the BH pairing prescription shifted $H_0$ by $\sim0.5\sigma$, while including a mass- and redshift-independent spin distribution had little effect.

For an O5-like catalog with two stationary peaks and fixed $w$ and $\Omega_m$, the fractional uncertainty on $H_0$ is $5.0\%$ when both peaks are assumed to be stationary in the recovery. It increases to $5.6\%$ when only the high-mass peak is free to evolve and to $19.6\%$ when both peaks are free to evolve (\autoref{tab:evo_h0} and \autoref{fig:hubble_combo}). In a separate catalog without a low-mass peak, we obtain a fractional uncertainty of $6.6\%$ if the high-mass peak is assumed to be stationary.
Assuming a non-evolving mass spectrum, \citet{Mali} found that the peaks near $9\,M_\odot$ and $32\,M_\odot$ in O3 data carry independent information about $H_0$. Our forecasts suggest that either peak can anchor the cosmological inference if its source-frame location is stationary.

With both peaks stationary, our O5 forecast of $5.0\%$ is close to the $\sim4.6\%$ we obtain by extrapolating the fixed-$\Omega_m$ result of \citet{forecast_comp} to five years.
They assume four detectors with a $70\%$ duty cycle each and an SNR threshold of 12, while we assume three detectors and a threshold of 8.

Neglecting evolution when it is present can bias the inferred $H_0$ value \citep{Mukherjee22, evo_bias}. In a separate O5-like simulation with an evolving high-mass peak, fitting a stationary mass spectrum biases our inference of the turnover mass. With a stationary low-mass peak, however, we find no significant bias in $H_0$. Without this peak, the same analysis excludes the true $H_0$ at ${>}99\%$ credibility (\autoref{fig:misspc}).

For next-generation detectors, \citet{cosmo_rev} found that the low-mass peak drives much of the cosmological inference from BBHs. We extrapolate from 9,000 simulated Cosmic Explorer (CE) detections to $3\times10^5$ in five years, assuming uncertainties scale as $1/\sqrt{n_{\rm evt}}$. With $w$ and $\Omega_m$ fixed, we forecast $0.5\%$ precision on $H_0$ if only the high-mass peak is free to evolve, and $1.2\%$ if we allow both peaks to evolve. These uncertainties are comparable to those of current EM measurements \citep{planck_18, SH0ES_2022}.
When we vary all three cosmological parameters, the degeneracy between $H_0$ and $\Omega_m$ increases the five-year uncertainty on $H_0$ to $3.5\%$ even with a stationary low-mass peak.

\citet{will_forecast} found that an Advanced LIGO--Virgo network would constrain $H(z)$ most precisely at $z\simeq0.8$. For our 9,000-event CE catalog (two months of observations), the fractional uncertainty in $H(z)$ has a broad minimum near $z=2.1$ when the low-mass peak is stationary. Allowing both peaks to evolve more than doubles the uncertainty in $H(2)$, from $3.0\%$ to $7.1\%$ (Appendix~\ref{app:CE_Hz}).

Whether either peak can be treated as stationary remains an open astrophysical question.
Although our O5-like catalog provides an informative constraint on the evolution of the $10\,M_\odot$ peak, the remaining uncertainty in its evolution substantially limits the precision of the $H_0$ measurement.
The low- and high-mass portions of the BBH population may evolve differently, and the shapes and amplitudes of both features may change in ways our model does not capture \citep{two_peak_evo, exp_evo_2peak, glob_cluster_evo}. Observations of massive stars and astrometric measurements of BHs \citep{Gaia_BBH} could help establish the origins of these features.
A transition in the spin distribution with BH mass can provide an additional mass scale \citep{BBHSpin}. Modeling such a transition improved the spectral-siren constraint on $H_0$ with GWTC-6 \citep{GWCT6_cosmo}.

Spectral sirens can constrain $H_0$ even when both mass peaks are free to evolve. In our forecasts with fixed $w$ and $\Omega_m$, establishing that the $10\,M_\odot$ peak is stationary would reduce the fractional uncertainty on $H_0$ by factors of $3.5$ for O5 and $2.45$ for CE.

\begin{acknowledgments}
We thank  K.~Leyde and A.~Hussain for useful conversations. 
AM is supported by NSF Grant No.~DGE-2437839.
The Flatiron Institute is a division of the Simons Foundation.
This material is based upon work supported by NSF's LIGO Laboratory which is a major facility fully funded by the National Science Foundation.
This paper carries LIGO document number LIGO-P2600689.

\end{acknowledgments}

\appendix

\section{Population Model} \label{app:model}

This appendix gives the complete functional form of the population model, which we adapt from \citet{pop_model}. The model factorizes into a distribution over primary mass and mass ratio, a redshift-dependent merger rate, and (for the GWTC-5 analysis only) a spin distribution. The primary mass distribution is a mixture of three components: a mapping from stellar core mass onto black hole masses (forming a power law and peak near $m_{\rm tr}$), a low-mass Gaussian peak, and a high-mass power-law tail. We build up each component in turn, then describe the models for the pairing function, merger rate, and spin model. Several elements (the logistic edges on the IMF and tail, and the low-mass window) are numerical regularizations that keep the density and its gradients smooth. Fixed constants are collected in \autoref{tab:fixed}. Masses are in the source frame unless stated otherwise. The full implementation is available on GitHub \citep{gw_pop_cosmo_inference}.

\begin{table}
\centering
\caption{Fixed quantities in the population model.}
\label{tab:fixed}
\begin{tabular}{lcc}
\hline\hline
Quantity & Symbol & Value\\
\hline
IMF break & $M_{\rm break}$ & $20\,M_\odot$\\
IMF floor & $M_{\rm floor}$ & $6\,M_\odot$ \\
IMF low-mass taper location / relative width & $M_{I,\rm min}$, $w_I$ & $4\,M_\odot$, $0.05$ \\
Tail edge relative width & $w_{\rm PL}$ & $0.05$\\
Minimum BH mass & $m_{\rm BH,min}$ & $1.5\,M_\odot$ (GWTC-5), $3\,M_\odot$ (O5 and CE)\\
Low-mass window width & $\delta m$ & $1.6\,M_\odot$\\
Maximum redshift in inference & $z_{\rm max}$ & $3$ (GWTC-5), $6.5$ (O5), $40$ (CE)\\
Lower mass integration bound & $m_{\rm lo}$ & $1.5\, M_\odot$\\
Upper mass integration bound & $m_{\rm hi}$& $100\, M_\odot$\\
\hline
\multicolumn{3}{l}{\footnotesize\textsc{Note}---For catalog generation we use $z_{\rm max}=6.5$ (O5) and $21$ (CE). For CE we also require $z_{\rm obs}<15$.}\\
\end{tabular}
\end{table}

\subsection{Primary Mass Model}
The initial mass function (IMF) of stellar cores, $M_I$, is a broken power law with a fixed break at $M_{\rm break}=20\,M_\odot$, slope $-a$ below the break and $-b$ above it. We flatten the power law below a floor $M_{\rm floor}=6\,M_\odot$ and apply a smooth low-mass taper at $M_{I,\rm min}=4\,M_\odot$:

\begin{equation}
    \frac{dN}{dM_I} \propto S_I(M_I)\,
    \begin{cases}
        \left(\tilde M_I/M_{\rm break}\right)^{-a}, & \tilde M_I < M_{\rm break},\\[2pt]
        \left(\tilde M_I/M_{\rm break}\right)^{-b}, & \tilde M_I \geq M_{\rm break},
    \end{cases}
    \qquad \tilde M_I \equiv \max(M_I, M_{\rm floor}),
\end{equation}
with the logistic taper
\begin{equation}
    S_I(M_I) = \left[1+\exp\!\left(-\frac{M_I-M_{I,\rm min}}{w_I\,M_{I,\rm min}}\right)\right]^{-1}, \qquad w_I = 0.05 .
\end{equation}
This floor prevents the power law from diverging toward the arbitrary lower integration limit. The floor keeps support down to $M_{I,\rm min}$ but lets the power law be informed by the data only above $\sim\!M_{\rm floor}$.

The median BH mass produced by a core of mass $M_I$ is
\begin{equation}
    \mu(M_I \mid z) =
    \begin{cases}
        M_I, & M_I < m_{\rm tr}(z),\\[4pt]
        M_{\rm BH,max}(z) - \dfrac{\left(M_I - M_I^{\rm peak}\right)^2}{4\ \Delta m}, & M_I \geq m_{\rm tr}(z),
    \end{cases}
\end{equation}
where $\Delta m \equiv M_{\rm BH,max}-m_{\rm tr}$ and $M_I^{\rm peak}\equiv 2\ M_{\rm BH,max}-m_{\rm tr}$. The two branches join continuously (and with continuous slope) at $m_{\rm tr}$, and $\mu$ reaches its maximum, $M_{\rm BH,max}$, at $M_I=M_I^{\rm peak}$. For core masses above $M_I^{\rm peak}$, $\mu$ drops off steeply (see \autoref{fig:mergers}).  

The transition mass evolves linearly in $z/(1+z)$,
\begin{equation}
    m_{\rm tr}(z) = m_{\rm tr} + \dot m_{\rm tr}\left(1-\frac{1}{1+z}\right),
    \qquad
    M_{\rm BH,max}(z) = m_{\rm tr}(z) + \Delta m,
\end{equation}
where $m_{\rm tr}$ is the value at $z=0$ and $\Delta m$ is independent of redshift. Thus, $\dot m_{\text{tr}}$ gives the total change in $m_{\rm tr}$ between $z=0$ and $z\to\infty$.

Scatter about the map is log-normal with width $\sigma$:
\begin{equation}
    p(m \mid M_I, z) = \frac{1}{\sqrt{2\pi}\,\sigma\, m}\exp\!\left[-\frac{\left(\ln m - \ln\mu(M_I\mid z)\right)^2}{2\sigma^2}\right].
\end{equation}
The BH mass distribution produced by the IMF and map is the integral over core masses,
\begin{equation}
    p_{\rm map}(m\mid z) = \frac{1}{\mathcal{Z}_{\rm map}(z)}\int dM_I\,\frac{dN}{dM_I}\,p(m\mid M_I,z),
    \qquad
    \mathcal{Z}_{\rm map}(z)=\int_{m_{\rm lo}}^{m_{\rm hi}} dm \int dM_I\,\frac{dN}{dM_I}\,p(m\mid M_I,z),
\end{equation}
where the BH mass integration limits are $m_{\rm lo}=1.5\,M_\odot$ and $m_{\rm hi}=100\,M_\odot$ (see \autoref{tab:fixed}). We integrate over core masses $1\,M_\odot\leq M_I\leq 100\,M_\odot$ and replace nonpositive values of $\mu$ with $0.1\,M_\odot$ before evaluating $\ln\mu$. We set $p_{\rm map}=0$ for $m\geq m_{\rm hi}$.

The low-mass peak is a Gaussian $p_{\rm low}$ with mean $m_p(z)$ and width $\sigma_{\rm low}$, normalized to unit area before applying the low-mass window. We assign a log-uniform prior to $f_{\rm low}M_\odot/\sigma_{\rm low}$, which is proportional to the height of the weighted Gaussian (\autoref{tab:param_vals}). When the low-mass peak is absent, we set $f_{\rm low}=0$.
The location of the low-mass peak may evolve in the same way as the high-mass peak:
\begin{equation}
    m_p(z) = m_p + \dot m_{\text{low}}\left(1-\frac{1}{1+z}\right).
\end{equation}
Unless stated otherwise, we fix $\dot m_{\text{low}} = 0$ throughout this work.

We model higher-generation mergers with a power-law tail of slope $-c$. For $c>1$ we use
\begin{equation}
    p_{\rm PL}(m\mid z) = \frac{c-1}{M_{\rm BH,max}(z)}\left(\frac{m}{M_{\rm BH,max}(z)}\right)^{-c}\,T_{\rm PL}(m\mid z),
\end{equation}
where the power law alone integrates to unity above $M_{\rm BH,max}(z)$. The logistic factor
\begin{equation}
    T_{\rm PL}(m\mid z) = \left[1+\exp\!\left(-\frac{m-M_{\rm BH,max}(z)}{w_{\rm PL}\,M_{\rm BH,max}(z)}\right)\right]^{-1}, \qquad w_{\rm PL}=0.05,
\end{equation}
suppresses the tail smoothly below $M_{\rm BH,max}(z)$. For $c\leq 1$ the pure power law is not normalizable and the implementation suppresses the tail.

At the reference redshift $z_{\rm ref}=10^{-3}$, let $m_\ast=M_{\rm BH,max}(z_{\rm ref})$. We sample the logarithm of $r_{\rm PL}$, the ratio at $m_\ast$ of the power-law density before smoothing to the combined density of the other two components. For $c>1$ the corresponding mixture coefficient is
\begin{equation}\label{eq:tail_weight}
    f_{\rm PL} = r_{\rm PL}\,\frac{m_\ast}{c-1}
    \left[p_{\rm map}(m_\ast\mid z_{\rm ref}) + f_{\rm low}\,p_{\rm low}(m_\ast\mid z_{\rm ref})\right].
\end{equation}
We hold $f_{\rm PL}$ fixed with redshift. Since $T_{\rm PL}(m_\ast\mid z_{\rm ref})=1/2$, the density ratio after smoothing at this point is $r_{\rm PL}/2$.

The coefficients $1:f_{\rm low}:f_{\rm PL}$ specify relative weights before applying the low-mass window. The resulting mass function is
\begin{equation}\label{eq:pimass}
    \pi_m(m\mid z) = \mathcal{S}(m)\,\frac{p_{\rm map}(m\mid z)+f_{\rm low}\,p_{\rm low}(m\mid z)+f_{\rm PL}\,p_{\rm PL}(m\mid z)}{1+f_{\rm low}+f_{\rm PL}},
\end{equation}
where
\begin{equation}
    \mathcal{S}(m) =
    \begin{cases}
        0, & m\le m_{\rm BH,min},\\[2pt]
        \left[\exp\!\left(\dfrac{\delta m}{m-m_{\rm BH,min}}+\dfrac{\delta m}{m-m_{\rm BH,min}-\delta m}\right)+1\right]^{-1}, & m_{\rm BH,min}<m< m_{\rm BH,min}+\delta m,\\[8pt]
        1, & m \ge m_{\rm BH,min}+\delta m .
    \end{cases}
\end{equation}
The window rises smoothly from zero at $m_{\rm BH,min}$ to unity at $m_{\rm BH,min}+\delta m$, with $\delta m=1.6\,M_\odot$ in all analyses.

For $q$-based pairing (\autoref{eq:q_pair}), we draw $m_1$ from the mass distribution in \autoref{eq:pimass} and set $m_2=qm_1$, with $q$ drawn from
\[
    p(q\mid m_1) =
    \frac{q^\beta\,\mathcal{S}(qm_1)}
         {\displaystyle\int_0^1 u^\beta\,\mathcal{S}(um_1)\,du}.
\]
We use the same low-mass window $\mathcal{S}$ for both component masses. The LVK \textsc{Default} BBH model allows the lower edge and width of the window to differ between the two components \citep{GWTC4_pop, GWTC5_rates}. For total-mass pairing (\autoref{eq:mt_pair}), we weight independent draws from \autoref{eq:pimass} by $(m_1+m_2)^\beta$.

\subsection{Merger Rate}
The population model specifies the differential merger rate density $dN/(dm_1\,dq\,dV_c\,dt_s)$, the number of mergers per unit primary mass, mass ratio, comoving volume, and source-frame time. We factor it into a redshift dependence, a primary-mass distribution, a mass-ratio distribution, and an overall amplitude. The dimensionless redshift factor is

\begin{equation}\label{eq:Rz}
    g(z) =
    \begin{cases}
        \dfrac{(1+z)^{\lambda}}{1+\left(\frac{1+z}{1+z_{\text{peak}}}\right)^{\kappa}}, & z<z_{\rm max},\\[10pt]
        0, & z\geq z_{\rm max},
    \end{cases}
\end{equation}
with $z_{\rm max}$ given in \autoref{tab:fixed}. The function $g(z)$ scales as $(1+z)^\lambda$ at low redshift and as $(1+z)^{\lambda-\kappa}$ at high redshift, with $z_{\text{peak}}$ setting the break between the two regimes. We sample $\kappa$ through $\Delta\kappa=\kappa-\lambda$.

The full rate density is then
\begin{equation}\label{eq:rate_full}
    \frac{dN}{dm_1\,dq\,dV_c\,dt_s} = \mathcal{R}\,\pi(m_1,q,z\mid\Lambda), \qquad \pi \equiv \frac{g(z)\,p(m_1,q\mid z)}{m_{\rm ref}\,g(z_{\rm ref})\,p(m_{\rm ref},q_{\rm ref}\mid z_{\rm ref})},
\end{equation}
where $p(m_1,q\mid z)$ is the joint mass distribution set by the pairing function (\autoref{eq:mt_pair} or \autoref{eq:q_pair}), transformed from $(m_1,m_2)$ to $(m_1,q)$ with the Jacobian $m_1$, and using the mass function of \autoref{eq:pimass}.
The denominator fixes the amplitude at the reference point $(m_{\rm ref},q_{\rm ref},z_{\rm ref})=(30\,M_\odot,1,10^{-3})$, so that $\pi(m_{\rm ref},q_{\rm ref},z_{\rm ref})=1/m_{\rm ref}$ and
\begin{equation}
    \mathcal{R} = m_{\rm ref}\,\frac{dN}{dm_1\,dq\,dV_c\,dt_s}\bigg|_{(m_{\rm ref},q_{\rm ref},z_{\rm ref})}
\end{equation}
is the merger rate density per unit $\ln m_1$ and $q$ at that point, in units of $\mathrm{Gpc^{-3}\,yr^{-1}}$. This holds for both pairings.

\subsection{Marginalized Mass and Redshift Distributions}\label{subsec:PPDs}

When calculating posterior predictive distributions (PPDs), we draw samples from the posterior, and evaluate the merger-rate distribution and its mass and redshift dependence for each sample. Starting from the full population rate density, we obtain the differential merger rates as functions of primary mass and mass ratio by marginalizing over $q$ and $m_1$, respectively.

\[
\frac{dR}{dm_1}(z) = \int dq\,\frac{dN}{dm_1\,dq\,dV_c\,dt_s},
\qquad
\frac{dR}{dq}(z) = \int dm_1\,\frac{dN}{dm_1\,dq\,dV_c\,dt_s}.
\]

Similarly, the total merger-rate density as a function of redshift is obtained by integrating over both mass variables:

\[
R(z) \equiv \frac{dN}{dV_c\,dt_s} = \int dm_1\,dq\,\frac{dN}{dm_1\,dq\,dV_c\,dt_s}.
\]

We also calculate the conditional distributions $p(m_1\mid z)$ and $p(q\mid z)$ by normalizing the corresponding differential merger rates. These quantities are evaluated numerically on grids in $m_1$, $q$, and $z$, using trapezoidal integration. We perform these calculations separately for each posterior sample to obtain the corresponding posterior distributions.

\subsection{Spin distribution}\label{subsec:spins}

The spin population is independent of the masses and redshift, thus the full population density factorizes as $\pi(\theta\mid\Lambda)=\pi_{\rm mass,z}(m_1,q,z\mid\Lambda)\,\pi_{\rm spin}(\chi_1,\chi_2,\cos\theta_1,\cos\theta_2\mid\Lambda)$, where $\chi_i\in[0,1]$ are the spin magnitudes and $\theta_i$ the tilt angles of the primary and secondary BHs. The same spin distribution applies to both components.

The dimensionless spin magnitudes of the two black holes are drawn independently from a common Gaussian distribution, truncated to $[0,1]$ and renormalized over that range. The mean $\mu_\chi$ and width $\sigma_\chi$ of this distribution are sampled hyperparameters, with uniform priors $\mu_\chi \sim \mathcal{U}(0, 0.7)$ and $\sigma_\chi \sim \mathcal{U}(0.01, 1)$.

The azimuthal spin angles are assumed to be uniformly distributed. On the other hand, we model the cosines of spins tilts $\cos\theta_1$ and $\cos\theta_2$, as a mixture of two subpopulations, following the identically distributed prescription in \cite{GWTC5_rates}. In the isotropic subpopulation, each cosine is uniformly distributed on $[-1,1]$. 
In the other subpopulation, each cosine is drawn independently from a common Gaussian distribution, truncated to $[-1,1]$ and re-normalized over that range, with mean $\mu_t$ and width $\sigma_t$. The mixture is applied to the binary as a whole, with both spins in a given system belonging to the same subpopulation. The isotropic subpopulation has fractional weight $f_{\rm iso}$. We adopt the following priors: $f_{\rm iso} \sim \mathcal{U}(0, 1)$, $\mu_t \sim \mathcal{U}(-1, 1)$, and $\sigma_t \sim \mathcal{U}(0.05, 10)$.

The full spin density is therefore
\begin{equation}\label{eq:pi_spin}
\begin{aligned}
    \pi_{\rm spin}(\chi_1,\chi_2,\cos\theta_1,\cos\theta_2\mid\Lambda)
    = {}& \mathcal{N}_{[0,1]}(\chi_1;\mu_\chi,\sigma_\chi)\,\mathcal{N}_{[0,1]}(\chi_2;\mu_\chi,\sigma_\chi) \\
    &\times\Bigg[\frac{f_{\rm iso}}{4}+(1-f_{\rm iso})\prod_{i=1}^{2}\mathcal{N}_{[-1,1]}(\cos\theta_i;\mu_t,\sigma_t)\Bigg],
\end{aligned}
\end{equation}
where the factor $f_{\rm iso}/4$ is the product of two uniform densities, $\tfrac12\cdot\tfrac12$.

\section{Hierarchical likelihood and selection effects}\label{app:LL}

This appendix assembles the population model of \autoref{app:model} into the likelihood of \autoref{eq:LL}, including the conversion from detector-frame to source-frame variables and the Monte Carlo estimators for selection effects.

The GWTC-5 and mock PE samples and injections are specified in detector-frame variables, whereas the rate density of \autoref{eq:rate_full} is written in source-frame variables. For a given set of cosmological parameters, we convert each luminosity distance $d_L$ to a redshift $z$ and each detector-frame mass to a source-frame mass, $m_1=m_{1,\rm det}/(1+z)$. The cosmological parameters also enter the Jacobian in \autoref{eq:pi_det} through $dV_c/dz$ and $\partial d_L/\partial z$. When modeling spins, we use $\vartheta=(m_{1,\rm det},q,d_L,\chi_1,\chi_2,\cos\theta_1,\cos\theta_2)$. The PE samples provide the spin magnitudes and tilt angles. For the injections, we compute $\chi_i=|\mathbf{s}_i|$ and $\cos\theta_i=s_{i,z}/\chi_i$ from the Cartesian spins $\mathbf{s}_i$. We multiply the Cartesian spin draw density by $(2\pi)^2\chi_1^2\chi_2^2$ to account for the change of coordinates and integrate over both uniform spin azimuths. When omitting spins, as in all synthetic catalogs, we use $\vartheta=(m_{1,\rm det},q,d_L)$ and drop all spin factors below.

The population density in these variables is
\begin{equation}\label{eq:pi_det}
    \pi(\vartheta\mid\Lambda) = \pi\!\left(m_1,q,z\mid\Lambda\right)\,\frac{dV_c/dz}{(1+z)^2\,\partial d_L/\partial z}\times\pi_{\rm spin}(\chi_1,\chi_2,\cos\theta_1,\cos\theta_2\mid\Lambda),
\end{equation}
where on the right $\pi(m_1,q,z\mid\Lambda)$ is the source-frame shape of \autoref{eq:rate_full}, evaluated at the $m_1$ and $z$ implied by $\vartheta$ and $\Lambda_{\rm cosmo}$, and $\pi_{\rm spin}$ is the spin distribution of \autoref{subsec:spins}. The second factor is the Jacobian from source-frame to detector-frame variables: one power of $(1+z)$ comes from the mass transformation, one from time dilation, and the remaining terms convert comoving volume to luminosity distance. When spins are not included (when working with synthetic data) the last factor is omitted. 

The expected number of detections is $K(\Lambda)=\mathcal{R}\,\alpha(\Lambda)$ where $\pi$ sets the shape of the population and is scaled to equal $1/m_{\rm ref}$ at the reference point, so that $\mathcal{R}$ sets the overall amplitude. 
$\alpha(\Lambda)$ is the integral of $\pi(\vartheta\mid\Lambda)$ over the detectable population.
We estimate it using $N_{\rm draw}$ injections drawn from a density $\pi_{\rm draw}$. Only the $N_{\rm found}$ injections that pass the selection cuts contribute to the sum.

\begin{equation}\label{eq:alpha}
    \alpha(\Lambda)\approx\frac{1}{N_{\rm draw}}\sum_{k=1}^{N_{\rm found}} w_k,\qquad w_k=\frac{\pi(\vartheta_k\mid\Lambda)}{\pi_{\rm draw}(\vartheta_k)}.
\end{equation}

We estimate the single-event integral in \autoref{eq:LL} by importance reweighting the $N_s$ PE posterior samples $\vartheta_{ij}$ of each event from the PE prior $\pi_{\rm PE}$ to the population model,
\begin{equation}\label{eq:pi_pe}
    \int \mathcal{L}(d_i|\theta)\,\pi(\theta|\Lambda)\,d\theta \;\propto\; \frac{1}{N_s}\sum_{j=1}^{N_s} w_{ij},\qquad
    w_{ij}=\frac{\pi(\vartheta_{ij}\mid\Lambda)}{\pi_{\rm PE}(\vartheta_{ij})},
\end{equation}
where we have dropped constants that do not depend on $\Lambda$. For the synthetic data, $\pi_{\rm PE}$ is a constant by construction (\autoref{subsec:PE_real}) and can be omitted. 

Substituting \autoref{eq:alpha} and \autoref{eq:pi_pe} into \autoref{eq:LL} gives the likelihood at fixed $\mathcal{R}$,
\begin{equation}\label{eq:LL_full}
    \mathcal{L}(\{d\}\mid\Lambda)\propto \mathcal{R}^{N_{\rm evt}}\,e^{-\mathcal{R}\,\alpha(\Lambda)}\prod_{i=1}^{N_{\rm evt}}\frac{1}{N_s}\sum_{j=1}^{N_s} w_{ij}.
\end{equation}

Because $\alpha$ and the single-event integrals are Monte Carlo estimates, the likelihood is only reliable where these estimates have enough effective samples \citep{bayes_GW_issue}. We define the effective sample size of event $i$ as 
\[ N_{{\rm eff},i}=\frac{
\left(\sum_j w_{ij}\right)^2}{\sum_j w_{ij}^2},\] and that of the selection estimate as 
\[N_{\rm eff,sel}=\frac{\alpha^2}{\sigma_\alpha^2},\]
where 
\[\sigma_\alpha^2=N_{\rm draw}^{-2}\sum_{k=1}^{N_{\rm found}} w_k^2-\frac{\alpha^2}{N_{\rm draw}}.\]
To favor regions where the likelihood is well estimated, we add two smooth penalty terms to the log-posterior. Each approaches zero as its criterion is satisfied by a wider margin and decreases approximately linearly for large violations,
\begin{align}
    \ln\mathcal{P}_{\rm evt} &\approx -\max\!\left[0,\;\frac{\sum_i 1/N_{{\rm eff},i}-V_{\max}}{0.05\,V_{\max}}\right],\\
    \ln\mathcal{P}_{\rm sel} &\approx -\max\!\left[0,\;\frac{4N_{\rm evt}-N_{\rm eff,sel}}{0.05\cdot4N_{\rm evt}}\right],
\end{align}
with $V_{\max}=5$. The first term penalizes draws for which the estimated contribution of the event integrals to the Monte Carlo variance of the log-likelihood exceeds $V_{\max}$. The second penalizes $N_{\rm eff,sel}<4N_{\rm evt}$ \citep{Farr_neff}. In practice, we replace $\max(0,x)$ with $\ln(1+e^x)$ so that the gradients used by NUTS remain continuous. In the first sum, $N_{{\rm eff},i}$ is clipped to be at least $1$.

\section{Synthetic Data Generation}\label{app:PE}

We begin by drawing component masses and redshifts jointly from the population model specified by $\Lambda_{\text{pop}}$. We weight the source-frame merger-rate density by $(dV_c/dz)/(1+z)$ to account for the comoving-volume element and cosmological time dilation. We use the same cosmology $\Lambda_{\text{cosmo}}$ to compute the comoving-volume element and the luminosity distance to each source.

We define the projection factor $\Theta$ in terms of the Finn--Chernoff parameter $\Theta_{\mathrm{FC}}$ \citep{Finn_chernoff} as
\begin{equation}\label{eq:FC}
    \Theta \equiv \frac{\Theta_{\mathrm{FC}}}{4}
    = \sqrt{F_+^2 \left(\frac{1+\cos^2\iota}{2}\right)^2 + F_\times^2 \cos^2\iota},
\end{equation}
where $F_+$ and $F_\times$ are the detector antenna response functions and $\iota$ is the angle between the binary's orbital angular momentum and the line of sight. The antenna response functions depend on the sky position and polarization angle of the binary. With this normalization, $\Theta=1$ for a face-on binary at an optimal sky position. Following \citet{Roy25}, we draw $\Theta$ directly from a $\mathrm{Beta}(2,4)$ distribution on $[0,1]$ to approximate the distribution of projection factors for isotropic sky positions and binary orientations.

We next compute SNR values, $\rho$ for each event. 
We define detectability using an SNR threshold rather than a false-alarm-rate (FAR) threshold in all mock catalogs, implicitly assuming Gaussian detector noise. We calculate the single-detector optimal SNR on a grid of primary detector-frame masses and mass ratios. For this calculation, we fix the luminosity distance to $d_{L,\mathrm{fid}}=1\,\mathrm{Gpc}$ and the projection factor to $\Theta_{\mathrm{fid}}=1$. We compute the optimal SNR using the \texttt{ripplegw} implementation of IMRPhenomD \citep{ripplegw} and the noise power spectral density of a fiducial detector in our mock network. We then interpolate over the mass and mass-ratio grid to construct a function $\rho_{\mathrm{interp}}$, which gives the single-detector optimal SNR at the fiducial distance and projection factor:

\begin{equation}\label{eq:rho_0}
\rho_{0}\equiv\rho_{\text{interp}}(m_{1, \text{det}}, q \mid d_L=1\,\mathrm{Gpc}, \Theta=1),
\end{equation}

We evaluate this function at each event's detector-frame primary mass and mass ratio to obtain $\rho_0$ for every event in the catalog. We then calculate the full network SNR as
\begin{equation}\label{eq:rho}
     \rho= \rho_0\frac{\Theta}{\Theta_{\text{fid}}}\frac{d_{L, \text{fid}}}{d_L}\sqrt{n_{\text{det}}} =\rho_0\cdot \Theta \frac{1\,\mathrm{Gpc}}{d_L} \sqrt{n_{\text{det}}}.
\end{equation}

where $n_{\text{det}}$ is the number of detectors which observed the event (three and two for the mock 2030 and 2040 catalogs, respectively).

Since the event likelihoods cannot be expected to peak at the true values, we define \textit{observed} SNR as
\begin{equation}
\rho_{\text{obs}}\sim \mathcal{N}_{[0,\infty)}(\rho, \sqrt{n_{\text{det}}})
\end{equation}
 and require $\rho_{\text{obs}}>8$.
For detected events that survive this cut, we generate observed values of the chirp mass $\mathcal{M}_c$, mass ratio $q$, and $\Theta$ by scattering their true values with Gaussian measurement noise:
\begin{equation}
\ln{\mathcal{M}_c}^{\text{det, obs}} \sim \mathcal{N}(\ln{\mathcal{M}_c^{\text{det}}}, \sigma_{\ln\mathcal{M}_c}),
\end{equation}
\begin{equation}
q^{\text{obs}} \sim \mathcal{N}_{[0, 1]}(q,  \sigma_{q}),
\end{equation}
\begin{equation}
\Theta^{\text{obs}} \sim \mathcal{N}_{[0, 1]}(\Theta,  \sigma_{\Theta}).
\end{equation} 
These observed values set the centers of the Gaussian proposals used in mock PE before truncation. We set the noise amplitudes using empirically calibrated SNR-dependent scalings:
\begin{equation}
\sigma_{\ln \mathcal{M}_c} = \frac{0.1}{\rho_{\rm{obs}}},\qquad
\sigma_q = \frac{1.7}{\rho_{\rm{obs}}}, \qquad
\sigma_{\Theta} = \frac{1.1}{\rho_{\rm{obs}}} \, .
\end{equation}
The coefficients were calibrated using confident events in GWTC-4 and GWTC-5 \citep{GWTC4, GWTC5}.

\subsection{Mock Parameter Estimation}\label{subsec:PE_real}

We adapt the mock PE procedure of \citet{Roy25}. For each event, we generate $10n$ trials and resample them to obtain $n=6000$ posterior samples. For each trial $i$, we draw the log detector-frame chirp mass from
\begin{equation}
    \ln\mathcal{M}_{c,i}^{\mathrm{det}} \sim \mathcal{N}\!\left(\ln\mathcal{M}_c^{\mathrm{det,obs}},\sigma_{\ln\mathcal{M}_c}\right).
\end{equation}
For each $x\in\{q,\Theta\}$, we draw $20n$ candidates from $\mathcal{N}_{[0,1]}(x^{\mathrm{obs}},\sigma_x)$ and resample $10n$ values with weights proportional to $1/Z_x(x)$. This step targets the intermediate density
\begin{equation}
    p_{\mathrm{int}}(x\mid x^{\mathrm{obs}}) \propto
    \frac{\exp[-(x-x^{\mathrm{obs}})^2/(2\sigma_x^2)]}{Z_x(x)},\quad 0\leq x\leq 1,
\end{equation}
\begin{equation}
    Z_x(x)=\Phi\!\left(\frac{1-x}{\sigma_x}\right)-\Phi\!\left(\frac{-x}{\sigma_x}\right),
\end{equation}
where $\Phi$ is the standard normal CDF and $Z_x(x)$ normalizes the likelihood for $x^{\mathrm{obs}}\in[0,1]$ at fixed $x$.

For each trial, we invert \autoref{eq:rho} to write $d_{L,i}=C_i/\rho_i$, where
\begin{equation}
    C_i=d_{L,\mathrm{fid}}\, \frac{\Theta_i}{\Theta_{\mathrm{fid}}}\,
    \rho_0(m_{1,i}^{\mathrm{det}},q_i)\, \sqrt{n_{\mathrm{det}}}\, .
\end{equation}
We draw $\rho_i$ from a Gaussian centered on $\rho_{\mathrm{obs}}$ with width $s=\sqrt{n_{\mathrm{det}}}$, truncated below at $\rho_{\min,i}$. For O5, we set $\rho_{\min,i}=0$ and resample the SNR draws with weights proportional to $1/\Phi(\rho_i/s)$. For CE, we set $\rho_{\min,i}=C_i/d_{L,\max}$, where $d_{L,\max}$ is the luminosity distance at the maximum redshift of the injected population ($z=21$). We include the CE truncation correction in the final resampling step.

Finally, we draw $n$ equally weighted mock PE samples by resampling the trials with replacement using the weights
\begin{equation}
    \begin{aligned}
    w_i &\propto m_{1,i}^{\mathrm{det}}\frac{d_{L,i}}{\rho_i}\,
    \mathrm{Beta}(\Theta_i\mid 2,4)\\
    &\quad\times\begin{cases}
        1, & \mathrm{O5},\\
        \displaystyle\frac{\Phi[(\rho_{\mathrm{obs}}-\rho_{\min,i})/s]}{\Phi(\rho_i/s)}, & \mathrm{CE}.
    \end{cases}
    \end{aligned}
\end{equation}
The factor $m_{1,i}^{\mathrm{det}}d_{L,i}/\rho_i$ is the absolute Jacobian determinant for the change of variables from $(\ln\mathcal{M}_c^{\mathrm{det}},q,\rho)$ to $(m_1^{\mathrm{det}},q,d_L)$ at fixed $\Theta$. The beta density supplies the prior on $\Theta$. In the hierarchical analysis, we take the PE prior in $(m_1^{\mathrm{det}},q,d_L)$ to be constant over the sampled support, so it drops out of \autoref{eq:pi_pe}.

\subsection{Mock Selection Effects}
Before generating mock PE samples, we apply a mass cut with acceptance probability $S(m_{1,\mathrm{obs}})S(m_{2,\mathrm{obs}})$, where the source-frame component masses are calculated from the observed chirp mass, mass ratio, and luminosity distance. The selection function $S$ is zero below $m_{\mathrm{min,sel}}=5.5$ and smoothly transitions to full inclusion over a width $\delta_{m,\mathrm{sel}}=1$, reaching unity at $m_{\mathrm{min,sel}}+\delta_{m,\mathrm{sel}}$. This prescription is analogous, though not identical, to the requirement applied to real data that $\mathbb{P}(m_2>2.5\,M_\odot)>0.5$.
This selection cut is particularly important for analyses in which we infer the Hubble constant. Our population model has a fixed intrinsic minimum black hole mass, $m_{\rm BH,min}$, which is also held fixed during inference. This minimum mass anchors the mass distribution across redshifts and could therefore provide strong constraints on $H_0$. However, the true minimum black hole mass is not known, so allowing the analysis to exploit this sharp intrinsic boundary yields artificially tight cosmological constraints. We therefore choose $m_{\mathrm{min,sel}}>m_{\rm BH,min}$, ensuring that the selection suppresses events near the intrinsic mass boundary and prevents it from acting as an artificially informative anchor for $H_0$.

For mock CE data, we impose an additional selection cut of $z_{\text{obs}}<15$. We calculate $z_{\text{obs}}$ by inverting \autoref{eq:rho} with $\rho=\rho_{\text{obs}}$ and $\Theta=\Theta_{\text{obs}}$ to find $d_{L, \text{obs}}$. From there, we calculate $z_{\text{obs}}$ according to $\Lambda_{\text{cosmo}}$. At higher redshifts, the composition and properties of the merging BBH population are uncertain. For example, Population III stars and primordial black holes may introduce additional structure into the mass distribution \citep{pop3, pbh}. It is also possible that the merger rate declines to zero at high redshift, which would introduce a sharp feature which could provide additional cosmological information. Given this, we conservatively assume the least informative scenario and exclude events with $z_{\text{obs}}\geq 15$ from our inference.

We generate a catalog substantially larger than any of our target mock datasets. For a desired catalog size of $n_{\mathrm{evt}}$, we use the first $n_{\mathrm{evt}}$ events as the observed catalog and reserve the remaining events as selection samples. For these selection samples, we use only the observed event parameters to apply the same cuts imposed on the observed catalog. We apply these cuts to the injection-derived selection samples to ensure that the selection effects are estimated consistently with the observed-event selection. For the catalog of observed events, we also must obtain mock PE samples.

\section{Cosmic Explorer constraints on the expansion rate}\label{app:CE_Hz}

\begin{figure}[htbp]
    \centering
    \includegraphics[width=.96\linewidth]{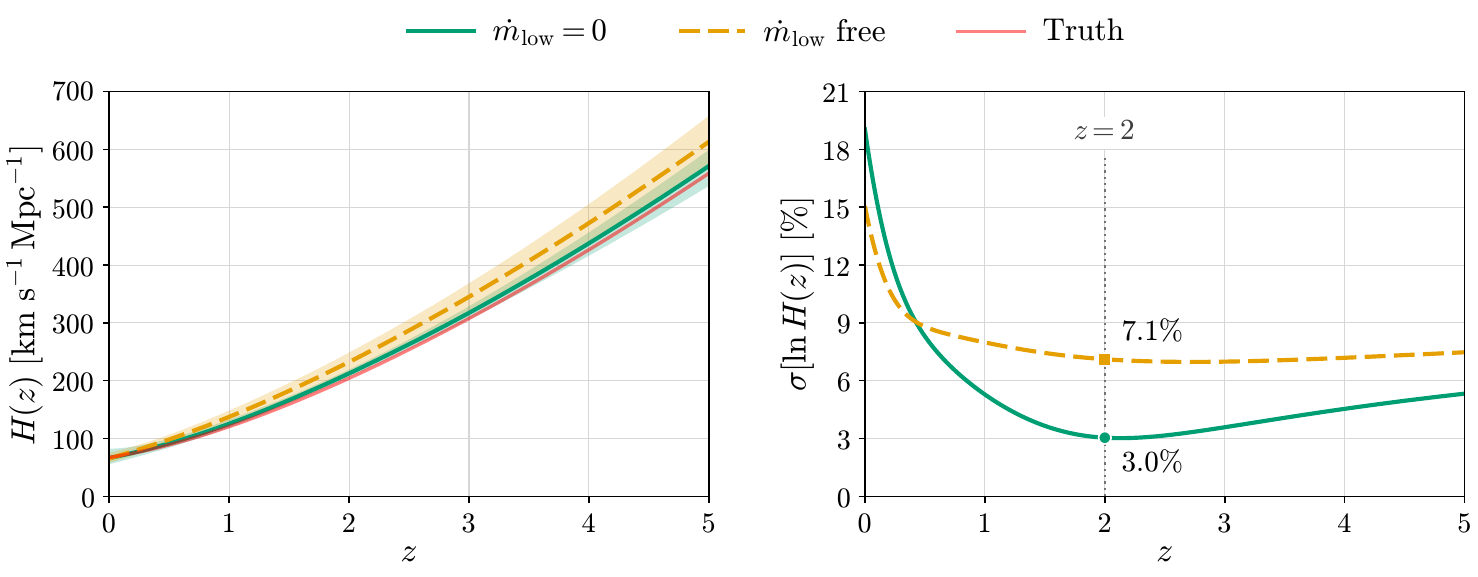}
    \caption{Expansion history inferred from two months of mock CE observations. The high-mass peak is allowed to evolve in both analyses. (Left) Posterior medians and pointwise symmetric $68\%$ credible intervals for $H(z)$, with the injected expansion history in red. (Right) Fractional uncertainty in $H(z)$. The markers compare the two models at $z=2$.}
    \label{fig:CE_Hz}
\end{figure}

For each joint posterior sample from the two analyses in \autoref{fig:CE_fullcosmo} with $H_0$, $\Omega_m$, and $w$ free, we compute
\begin{equation}
    H(z) = H_0\sqrt{\Omega_m\left(1+z\right)^3 + \left(1-\Omega_m\right)\left(1+z\right)^{3(1+w)}}\,.
\end{equation}
In \autoref{fig:CE_Hz}, we use the posterior standard deviation $\sigma[\ln H(z)]$ as a proxy for fractional precision, since $\Delta\ln H\simeq\Delta H/H$ for small variations. At $z=2$, the posterior median and symmetric $68\%$ credible interval are $212.6^{+6.6}_{-6.3}\,\kmsMpc$ for a stationary low-mass peak and $232.4^{+16.3}_{-16.2}\,\kmsMpc$ when both peaks are allowed to evolve. For this mock catalog, the injected value of $204.3\,\kmsMpc$ lies below both symmetric $68\%$ intervals and within the symmetric $90\%$ interval only for a stationary low-mass peak.

\bibliography{bib}{}
\bibliographystyle{aasjournalv7}

\end{document}